\documentclass[11pt,a4paper]{article}
\usepackage[T1]{fontenc}
\usepackage[utf8]{inputenc}
\usepackage{amsmath,amssymb}
\usepackage{graphicx}
\usepackage{booktabs}
\usepackage{caption}
\usepackage{natbib}
\usepackage{setspace}
\DeclareUnicodeCharacter{03B2}{$\beta$}
\DeclareUnicodeCharacter{03B1}{$\alpha$}
\DeclareUnicodeCharacter{0393}{$\Gamma$}
\DeclareUnicodeCharacter{0394}{$\Delta$}
\DeclareUnicodeCharacter{03B5}{$\varepsilon$}
\DeclareUnicodeCharacter{2212}{$-$}
\DeclareUnicodeCharacter{2248}{$\approx$}
\DeclareUnicodeCharacter{2264}{$\le$}
\DeclareUnicodeCharacter{2265}{$\ge$}
\DeclareUnicodeCharacter{00D7}{$\times$}
\DeclareUnicodeCharacter{00C5}{\AA}

\usepackage[margin=2.5cm]{geometry}
\usepackage{hyperref}
\hypersetup{pdftitle={Interstitial hydrogen in biaxially strained vanadium: tetrahedral ground state and a soft octahedral saddle},pdfauthor={Xin Xiao}}

\newcommand{\Oz}{\ensuremath{\mathrm{O}_z}}
\newcommand{\Ox}{\ensuremath{\mathrm{O}_x}}
\newcommand{\Tsite}{\ensuremath{\mathrm{T}}}
\newcommand{\dH}{\Delta H}
\newcommand{\ang}{\AA}

\title{\bfseries Interstitial hydrogen in biaxially strained vanadium:
tetrahedral ground state and a soft octahedral saddle}

\author{Xin Xiao$^{\ast}$\\
\small School of Electronic Technology and Engineering,\\
\small Shanghai Technical Institute of Electronics and Information,\\
\small Shanghai 201411, China\\
\small $^{\ast}$Corresponding author: \texttt{xiaoxin@stiei.edu.cn}}

\date{\today}

\begin{document}
\maketitle

\begin{abstract}
Whether interstitial hydrogen in bcc vanadium prefers the tetrahedral
(T) site or the octahedral site $\Oz$ under biaxial strain is contested:
earlier comparisons mixed relaxation levels. Relaxing all coordinates in
cells $c=1/2$, $1/4$, $1/8$ under $-6$ to $+6\,\%$ strain, $\Tsite$
is the lowest minimum. The reported $\Oz$ stabilisation is an artefact of
unrelaxed geometries; $\Oz$-started relaxations return to the $\Tsite$
well. The static $\Tsite$--$\Oz$ barrier ($0.651$, $0.273$, $0.180$~eV)
falls to $0.202$ and $0.029$~eV at $-4\,\%$ and to $0.063$~eV and below
$0.1$~meV at $-6\,\%$ for $c=1/2$, $1/4$. $\Oz$ is a second-order
saddle: a twofold degenerate $E_u$ mode ($401$--$1020$~cm$^{-1}$,
imaginary) makes the barrier an upper bound. A 17-atom cell lowers the
minimum by $143$ and $112$~meV/H, so eight-atom values are upper bounds.
Zero-point energy shifts formation energies by $0.13$--$0.16$~eV/H. The
$c/a$ protocol over-constrains the axial ratio by $2.6$--$3.5\,\%$.
\end{abstract}

\vspace{0.5em}

\section*{Statement of novelty}

Earlier work on H in bcc V compared unrelaxed or partly relaxed structures
at fixed strain and concluded that compression stabilises the octahedral
site. We show that this conclusion is an artefact of the comparison. Our
contribution is threefold: a relaxation protocol in which every internal
coordinate moves at the imposed lattice, which reverses the reported site
preference; a demonstration that $\Oz$ is a second-order saddle whose
$E_u$ instability makes the symmetric barrier an upper bound rather than a
transition-state barrier; and an explicit cell-size ladder ($4$, $8$ and
$17$ atoms) showing that the eight-atom site energies are upper bounds,
with the numerical limit of each statement stated in the text.

\section{Introduction}

Hydrogen dissolves exothermically in bcc vanadium and occupies
interstitial sites whose relative stability controls diffusion, trapping
and the thermodynamics of hydride formation
\citep{schober1979,wang1988}. The diffusivity of H in
bcc metals is unusually high and shows a strong isotope anomaly
\citep{sakamoto1985,rogan1994,dyer2005,hirata2018}; in nanostructured
V--H systems the NMR-measured diffusivity departs from the bulk
\citep{orimo2001}. Early neutron and
thermodynamic work placed H on the tetrahedral (T) site in the dilute
$\alpha$ phase~\citep{schober1979,degraaf1972}. In the ordered
$\beta_1$ dihydride V$_2$H, X-ray diffraction places the hydrogen atoms on
specific octahedral $\Oz$ interstices~\citep{noda1985}, whereas earlier
structural models of the $\beta$ hydride differ in the sites they assign
\citep{wanagel1972}; in Nb, alloying-induced lattice
distortion or irradiation defects can switch the occupancy
\citep{yagi2008,sugi2013,yagi2009}. Theoretically the two sites
are close in energy: total-energy calculations for bulk V place H lower
on the T site than on $\Oz$~\citep{ouyang2011,xin2016}; the difference is
of order a few tenths of an eV and sensitive to the lattice response, the
exchange-correlation functional and the H--H separation~\citep{wei2022,chen2026}.
Trapping at vacancies and at carbide interfaces, where the local site
hierarchy differs from that of the perfect lattice, is treated
separately~\citep{gui2013,tang2022}.

Epitaxial thin films and Fe/V superlattices add a further control knob.
Because the in-plane lattice parameter is fixed by the substrate, the
films accommodate hydrogen under biaxial strain, and the measured
pressure--composition isotherms and absorption enthalpies differ
substantially from those of bulk V
\citep{andersson1997,burkert2001,andersson2002}; for
V films the strain and finite-size contributions have recently been
separated experimentally~\citep{moldarev2025}. Part
of this shift is chemical (interface and coherence)~\citep{duda1997},
part is elastic.
Earlier work on Fe/V(001) superlattices separated finite-size from
interface effects~\citep{xin2014,zhang2026}, showed that the interlayer
exchange coupling itself responds to hydrogen loading~\citep{ostanin2000},
and established that compressive
strain forces H into $\Oz$ sites even at the lowest concentrations
\citep{xin2016}; the hydrogen-induced expansion is anisotropic,
with a strongly enhanced out-of-plane response~\citep{andersson1997}. That observation raises
the question addressed here: does the site preference itself change under
biaxial strain, and if so, is the change real or an artefact of
incomplete relaxation?

The rigid-lattice and relaxed pictures point in opposite
directions. In a rigid lattice, compression appears to stabilise
$\Oz$, because the octahedral site has more room along the strained
direction; our own unrelaxed single-point calculations
(Sec.~\ref{sec:sites}) place the crossing near $-5\,\%$ strain
(Fig.~\ref{fig:ground}a). Once the lattice is free to respond, calculations
that relax the internal coordinates at the imposed cell keep T lowest
\citep{ouyang2011,xin2016}:
expansion along $c$ and off-site displacement of H become decisive, as
we quantify below. The
two statements differ by the relaxation energy, which is not small: we
show below that relaxing the T-site geometry lowers the energy by up to
$0.45$~eV/H, and that distorting an $\Oz$ geometry releases up to
$1.6$~eV/H. A second complication is that $\Oz$ is not a minimum in the
harmonic sense: its $\Gamma$ spectrum in the 4-atom cell contains a two-fold
degenerate imaginary mode, so that a nominal $\Oz$ occupancy is a saddle of the
potential-energy surface. Any discussion of ``$\Oz$ versus T'' must
therefore specify whether the octahedral geometry is constrained or free
to distort.

Here we audit these issues for biaxially strained bcc V at three H/V
concentrations, with convergence checks on the cutoff, the $k$-mesh,
the supercell size and spin polarisation, and with an NEB calculation
whose band is constrained to the symmetric T--$\Oz$--T slice of the
energy surface.
Section~\ref{sec:methods} describes the protocol and its known bias;
Sec.~\ref{sec:results} presents site energies
(Secs.~\ref{sec:sites}--\ref{sec:saddle}), the electronic
(\ref{sec:pdos}) and vibrational (\ref{sec:phon}) fingerprints,
cell-size convergence (\ref{sec:conc}) and the strain window
(\ref{sec:window}); Sec.~\ref{sec:disc} discusses consequences and
Sec.~\ref{sec:concl} collects conclusions and limitations.

\section{Computational details}
\label{sec:methods}

\subsection{Electronic-structure settings}

Calculations were performed with the \textsc{Quantum ESPRESSO} package
\citep{giannozzi2017,giannozzi2009} using the PBEsol
exchange-correlation functional~\citep{perdew2008}. Both
pseudopotentials are the PBEsol-optimised tables, so the functional is
used consistently throughout. Electron--ion interactions were described by an ultrasoft pseudopotential for V
(\texttt{v\_pbesol\_v1.4.\allowbreak uspp.F.\allowbreak UPF}) and a norm-conserving ONCV
pseudopotential for H (\texttt{H\_ONCV\_PBEsol-1.0.\allowbreak upf}); both are standard library
tables, and the accuracy of pseudopotentials of this class has been documented in systematic
verification studies~\citep{prandini2018}. Wave
functions were expanded with cutoffs $E_{\rm cut}^{\rm wf}=50$~Ry and
$E_{\rm cut}^{\rho}=400$~Ry; the Brillouin zone was sampled with
Monkhorst--Pack meshes of $8\times8\times8$ ($c=1/2$),
$6\times6\times6$ ($c=1/4$) and $4\times4\times4$ ($c=1/8$) divisions,
with Marzari--Vanderbilt smearing of width $0.02$~Ry
\citep{marzari1999}. Self-consistency was converged to $10^{-8}$~Ry and
relaxation was stopped when every force component fell below
$10^{-4}$~Ry/bohr. Spin-polarised calculations for the three
representative cells gave vanishing moments
($|m|=0.00\,\mu_B$ on V, H and the neighbouring sites) and the same
formation energies as the spin-restricted runs, so all production
calculations were spin-restricted.

Phonons were obtained by density-functional perturbation theory
\citep{baroni2001} at the $\Gamma$ point of the 4-atom cell
($c=1/4$) and of the 2-atom cell ($c=1/2$); the zero-point energy of the
2-atom cell was additionally sampled on a $2\times2\times2$ $q$ mesh, which
lowers it by $1$~meV (Sec.~\ref{sec:phon}). Migration paths were
computed with the nudged-elastic-band (NEB) method
\citep{henkelman2000b} as implemented in \texttt{neb.x},
with five images and a path threshold of $0.05$~eV/\AA{}; no climbing
image was used, because the symmetric T$\to\Oz\to$T path places the
central image at the saddle by symmetry. The band was run without any
displacement of the trial path along the second unstable direction of
$\Oz$, so it samples the symmetric slice of the energy surface only, and
the threshold is the NEB stopping criterion rather than an
energy-resolution statement. The
rigid-lattice map of Fig.~\ref{fig:landscape} was obtained from
$208$ single-point calculations at $a_0$ with all other atoms held
fixed: $169$ points on a $0.04\,a$ grid in the $(y,z)$ plane of the
2-atom cell, $25$ points on a denser $0.02\,a$ collinear cut along $y$
at $z=0$ ($y=0.02$--$0.50$, thus including the $\Oz$ end member), and
$14$ site and displacement probes. The $27$ points plotted in
Fig.~\ref{fig:landscape} are this cut together with the $\Ox$ and T
site configurations; only the one-dimensional cut is shown, the
two-dimensional grid being summarised in the text.

\subsection{Lattice and strain protocol}

The equilibrium lattice parameter from a quadratic energy--volume fit
of four points is $a_0=2.9574$~\ang{} ($V_0=12.93$~\ang$^3$ per atom);
a full variable-cell relaxation gives $2.9573$~\ang{}
($V_0=25.8627$~\ang$^3$ per two-atom cell), i.e.\ the two agree to
$0.006\,\%$. This is $2.4\,\%$ below the experimental lattice constant of
bulk V ($3.03$~\ang), a larger underestimate than is usually reported
for PBEsol; a pseudopotential origin --- which we did not test by
repeating the fit with an alternative V table --- and a functional
origin cannot be separated at this level of accuracy. All production calculations are referred instead
to a rounded bulk-like reference $a_0=3.000$~\ang{}, which is
$+1.44\,\%$ above the calculated minimum and $1.0\,\%$ below the bulk
value; the strain labels therefore refer to a bulk-like film rather than
to the computational minimum. This offset does not cancel between
different studies --- an absolute formation energy quoted here would
shift if the reference lattice were changed --- but it is common to
every quantity in one strain column, because V, V+H and
$\tfrac12$H$_2$ are all evaluated at the same $a$; it therefore moves
the zero of that column and not the site differences within it. The
offset corresponds to $1.4\,\%$, about half of the $2\,\%$ spacing
between strain points, so it also does not introduce a strain
misassignment larger than the grid.

Biaxial strain was imposed in the $(001)$ plane as
\begin{equation}
a(\varepsilon)=a_0(1+\varepsilon),\qquad
c(\varepsilon)=a_0\left(1-\nu_{\rm imp}\,\varepsilon\right),
\qquad \nu_{\rm imp}=1.0439 ,
\label{eq:strain}
\end{equation}
corresponding to a Poisson ratio $\nu=0.343$. The cell volume is not
conserved: it changes by $-6.1\,\%$ at $\varepsilon=-6\,\%$ and
$+5.3\,\%$ at $+6\,\%$. The three H/V
concentrations were realised in $1\times1\times L$ cells with
$L=1,2,4$ ($2$, $4$ and $8$ V atoms), i.e.\ $c=1/2$, $1/4$ and $1/8$;
H was placed at T $(0.5,0.25,0)$, $\Oz$ $(0.5,0.5,0)$ or $\Ox$ $(0.5,0,0)$
in fractional coordinates of the $1\times1\times L$ cell, and all
internal coordinates and, where stated, the out-of-plane lattice
parameter were relaxed. The shape of these cells limits what the
concentration series can resolve: the in-plane periodic images of H
stay at $a$ in all three cells of this series, while the out-of-plane images sit at
$3.0$, $6.0$ and $12.0$~\ang{}, so increasing $L$ removes the
out-of-plane image pair only and leaves the in-plane pair in place.
The residual H--H interaction at $c=1/8$
(Sec.~\ref{sec:hh}) is therefore dominated by the in-plane image, and
$c=1/8$ is a finite-size comparison rather than a dilute limit.
In total more than 140 configurations were relaxed
independently: the majority start from one of the three high-symmetry
sites with the cell fixed, and 17 start from $\Oz$ with a small off-axis
displacement in the $x$--$z$ plane (\texttt{OzB} series), which probes whether the saddle is stable
against asymmetric distortions.

\paragraph{What is held fixed.} Four geometry types recur below and they
differ in exactly which degrees of freedom are free, so we state the
protocol once. (1)~\emph{Free} geometries (T and $\Ox$): H starts at the
ideal site, all $3N$ ionic coordinates are relaxed, and the in-plane lattice
constants and the axial ratio are held at the imposed values, and no cell
degree of freedom is relaxed, so every point of the fixed-cell comparison is
evaluated in the same cell. Cell-relaxing runs are type 4 below. (2)~\emph{Constrained} $\Oz$
($\Oz^{\rm sym}$): H is frozen at the ideal octahedral position
$(0.5,0.5,0)$, i.e.\ at $(0.25,0.25,0)$ in the 17-atom cell, while all V
atoms relax in the cell held fixed at the imposed in-plane strain and
axial ratio. This freezes only the three H coordinates; it does not freeze
the V sublattice and it relaxes no cell degree of freedom, so $\Tsite$ and
$\Oz^{\rm sym}$ are evaluated in identical cells and $\Delta E^{\ddagger}$
is a difference of two points on one fixed-cell energy surface. No explicit
ionic constraint was applied: placed at the ideal position the three H
coordinates are a symmetry-stationary point and the relaxation leaves them
there, which is equivalent to freezing them. The $\Gamma$-point phonon of
this geometry (Sec.~\ref{sec:phon}) shows the twofold $E_u$ mode to be
imaginary, i.e.\ the point is a saddle of the fixed-cell energy surface. The resulting energy is
the value of the symmetric T--$\Oz$--T slice at that point, an upper bound
to the barrier of that slice, and is never a free-standing $\Oz$ minimum.
(3)~\emph{Release} runs: H starts at $\Oz$ (or displaced off it) with no
constraint at all; these end in a T-centred minimum and are used only to
show that $\Oz$ is not a minimum. (4)~\emph{Relaxed-cell} runs
(Sec.~\ref{sec:window}) let the axial ratio relax as well. Every energy
labelled $\Oz^{\rm sym}$ in the tables is a type-2 value; all other
tabulated site energies are type 1.

Equation~\eqref{eq:strain} is the protocol used in earlier superlattice
studies, and it deserves a comment because it biases the comparison.
The relaxed $c/a$ of pristine V at the same in-plane strain is smaller
than the imposed value at every strain: $1.102$ versus $1.130$ at
$-6\,\%$, $0.972$ versus $1.000$ at $0\,\%$, $0.855$ versus $0.884$ at
$+6\,\%$. With H at T the relaxed ratio is larger than the imposed one
at every strain ($1.218$ versus $1.130$ at $-6\,\%$, $1.035$
versus $1.000$ at $0\,\%$, and $0.921$ versus $0.884$ at
$+6\,\%$). The imposed geometry
therefore over-constrains $c/a$ by $2.6$--$3.5\,\%$ with respect to the
hydrogen-free crystal, and this constraint contributes substantially to
the strain dependence discussed below, alongside the in-plane strain
itself. Section~\ref{sec:window} quantifies the effect by repeating the
site comparison at fixed in-plane strain with the axial ratio set to its
relaxed values.

\subsection{Convergence checks}

\begin{figure}[t]
\centering
\includegraphics[width=0.95\textwidth]{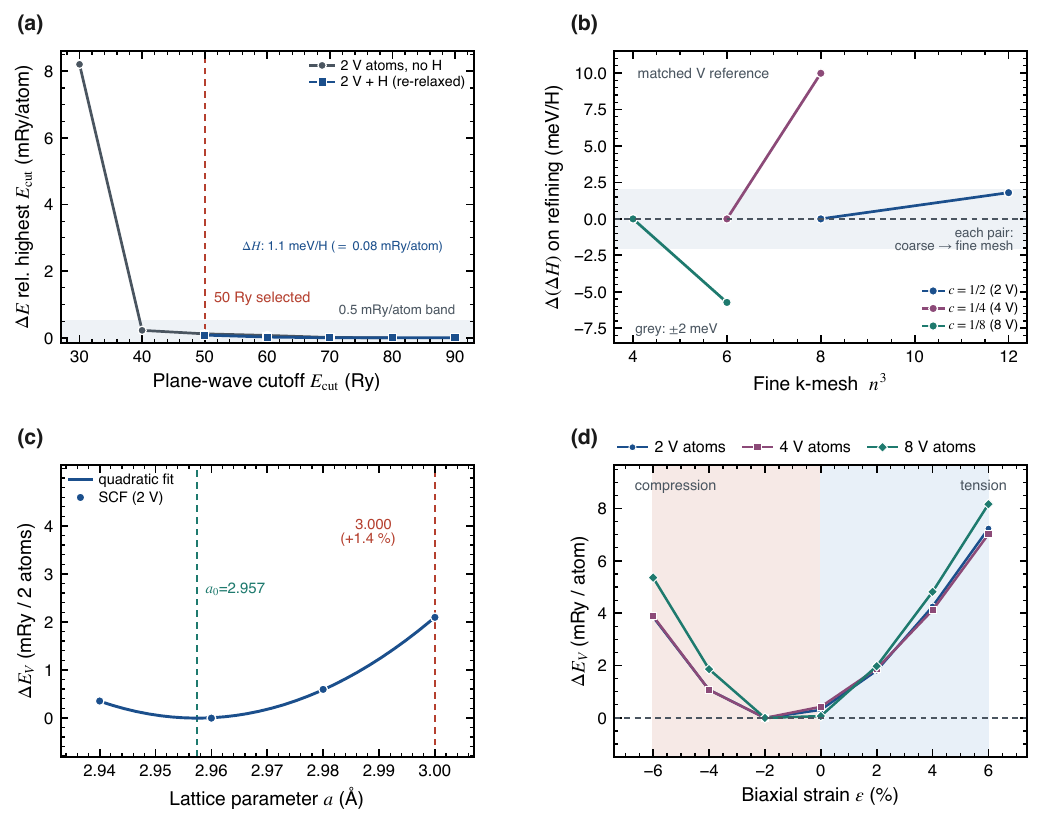}
\caption{Convergence of the total energy and of the site energies.
(a) Plane-wave cutoff for pristine V (grey) and for the H-loaded 2-atom
cell with H re-relaxed at each cutoff (blue), both as energy per atom (per H
for the loaded cell) relative to the highest cutoff; the selected $50$~Ry is
marked. (b) Change of $\dH({\Tsite})$ on refining the $k$-mesh, with the
pristine-V reference recomputed on the same mesh; the shaded band marks
$\pm2$~meV, which the 4- and 8-atom cells exceed. (c) Energy--volume relation of bcc V; the fit
gives $a_0=2.957$~\ang{} and the $3.000$~\ang{} reference corresponds to
$+1.4\,\%$. (d) Strain energy of pristine V per atom for the three cells; per cell the
curves would differ only by the atom count, and the residual
differences ($\le1.5$~mRy/atom) measure the cell-size error of this
quantity.}
\label{fig:conv}
\end{figure}

Four independent checks were performed, always with H re-relaxed at each
parameter value: (i) the plane-wave cutoff, 50--90~Ry, with and without
H; (ii) the $k$-mesh, refined to $12^3$, $8^3$ and $6^3$ for
$c=1/2$, $1/4$ and $1/8$ and with the pristine-V reference recomputed
on the \emph{same} mesh (mixing
meshes produces a spurious shift of about $0.30$~eV in the 8-atom cell);
(iii) the supercell size, from the 3-atom cell to the 17-atom
$2\times2\times2$ cell; and (iv) spin polarisation.
The results are collected in Fig.~\ref{fig:conv} and
Table~S1. Changing the cutoff from 50 to 90~Ry moves
$\dH({\Tsite})$ by $1.1$~meV/H and the barrier by
$1.2$~meV. Refining the $k$-mesh changes $\dH$ by $+1.8$~meV
($c=1/2$), $+10.0$~meV ($c=1/4$) and $-5.7$~meV ($c=1/8$). The $k$-mesh
term is therefore the largest of the parameter errors and, for the 4- and
8-atom cells, it exceeds the $\pm2$~meV band drawn in
Fig.~\ref{fig:conv}(b); it amounts to $4\,\%$ of the $0.273$~eV barrier of
the 4-atom cell and $2\,\%$ of the $0.651$ barrier of the 2-atom cell.
Accordingly, energies are tabulated to $1$~meV for internal consistency but
should be read with a numerical uncertainty of about $10$~meV, which is
still an order of magnitude below the cell-size effect of
Sec.~\ref{sec:conc} ($27$--$265$~meV/H).

\section{Results}
\label{sec:results}

\begin{figure}[t]
\centering
\includegraphics[width=0.95\textwidth]{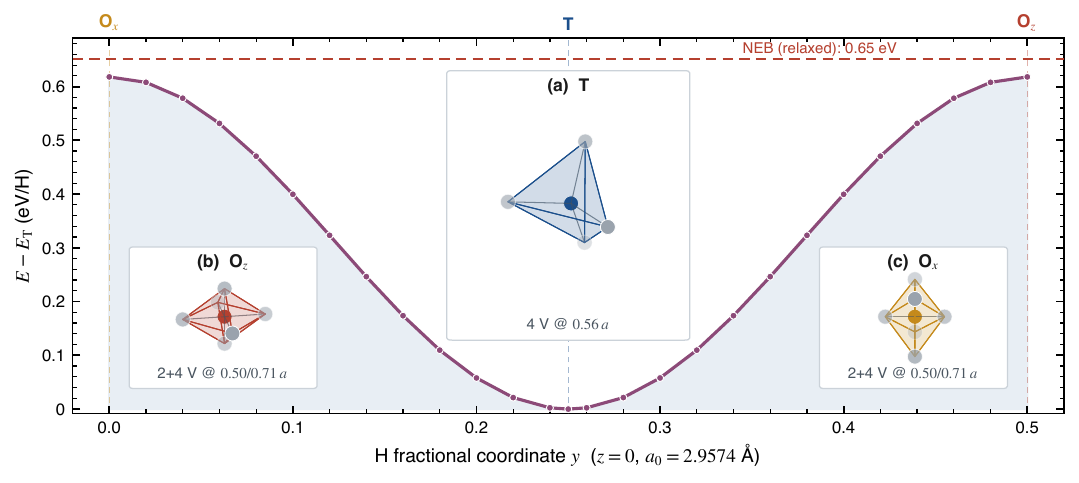}
\caption{Geometry and energy landscape of interstitial H in bcc V.
The main panel shows the rigid-lattice energy of H along the collinear $y$ cut
at $z=0$ in the 2-V cell ($a_0=2.9574$~\ang{}, all other atoms fixed),
referenced to the T minimum; $24$ interior points on a $0.02\,a$ grid
plus the three ideal sites $\Ox$, T and $\Oz$ are shown ($27$ points
in total). Circles joined by the solid line are the rigid-lattice
scan itself, the dashed vertical guides mark the ideal sites, and the
shaded area is the one-dimensional interstitial well; the dashed
horizontal line is the NEB barrier of
Sec.~\ref{sec:saddle}, computed at $a=3.000$~\ang{} with relaxed
endpoints. Insets (a)--(c) are embedded in the empty regions of
the main panel: T above the curve at its minimum, $\Oz$ in the lower
left and $\Ox$ in the lower right. They show the first coordination
polyhedra of T, $\Oz$ and $\Ox$ in the same cell: grey spheres are V, the coloured
sphere is H, and the translucent polyhedron joins the first V
neighbours (four at $0.56\,a$ for T; two at $0.50\,a$ and four at
$0.71\,a$ for the octahedral sites).}
\label{fig:landscape}
\end{figure}

Figure~\ref{fig:landscape} fixes the geometric vocabulary used below.
The tetrahedral (T) site is surrounded by four V at $0.56\,a$; the two
octahedral sites, $\Ox$ and $\Oz$, each have two V at $0.50\,a$ along
the axis that names them and four further V at $0.71\,a$
(insets of Fig.~\ref{fig:landscape}a--c, drawn within the main panel).
Scanning H along $y$ at $z=0$ (Fig.~\ref{fig:landscape}) shows that T is a genuine minimum, that the
profile is symmetric about it, and that both octahedral end members lie
$0.62$~eV above it on the rigid lattice. The transverse stiffness is
probed here by a single displacement rather than by a full map: a $0.04\,a$
displacement in $z$ already costs $\approx100$~meV at T, which makes the
channel strongly anisotropic, but we do not claim that it is strictly
one-dimensional. The NEB path of
Sec.~\ref{sec:saddle}, computed at the $0\,\%$ lattice ($a=3.000$~\ang{}),
reaches the same saddle at $0.65$~eV; the $33$~meV difference between
the two approaches arises from the $1.4\,\%$ change of lattice constant
and from the relaxation of the T well, which we do not separate here.

\subsection{Site energies under biaxial strain}
\label{sec:sites}

\begin{figure}[t]
\centering
\includegraphics[width=0.95\textwidth]{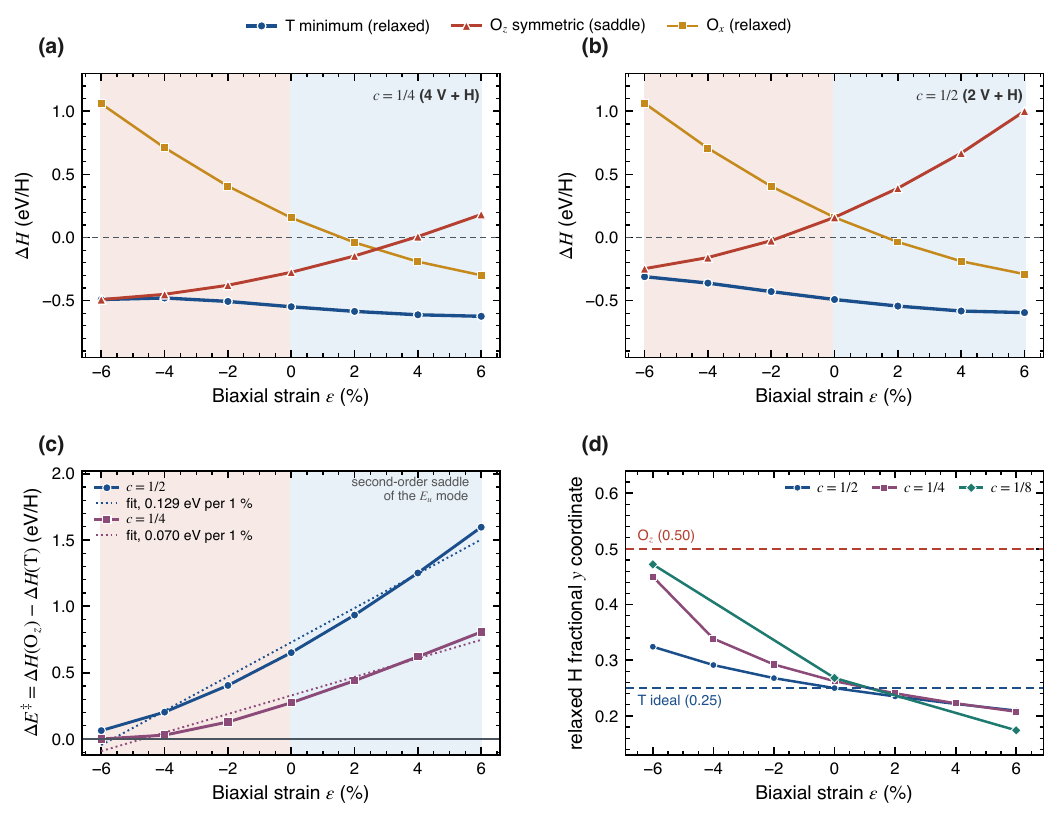}
\caption{Relaxed formation energies. (a) $c=1/4$: T minimum,
symmetry-constrained $\Oz$ saddle and $\Ox$. (b) $c=1/2$.
(c) Barrier $\Delta E^{\ddagger}=\dH(\Oz^{\rm sym})-\dH({\Tsite})$ for
the two concentrations with linear fits; the slopes are
$+0.129$~eV/$1\,\%$ ($c=1/2$) and $+0.070$~eV/$1\,\%$ ($c=1/4$).
(d) Relaxed fractional $y$ coordinate of H, showing the drift of the T
minimum towards $\Oz$ ($y=0.50$) under compression; the ideal T and
$\Oz$ values are marked.}
\label{fig:sites}
\end{figure}

Figure~\ref{fig:sites} collects the relaxed formation energies
\begin{equation}
\dH(\varepsilon)=E_{\rm V+H}(\varepsilon)-E_{\rm V}(\varepsilon)
-\tfrac12 E_{\rm H_2},
\end{equation}
where $E_{\rm H_2}=-2.29193$~Ry is the total energy of an H$_2$
molecule in a $14$~\ang{} cubic box at $d=0.741$~\ang{}. A seven-point
scan of the H$_2$ potential, fitted by a parabola about its minimum,
gives $d=0.7594$~\ang{} and $E=-2.29235$~Ry (force constant
$536.5$~N/m, harmonic frequency $4251$~cm$^{-1}$;
Sec.~\ref{sec:phon}); using that minimum would shift every absolute
$\dH$ below by $+2.8$~meV/H and leave all energy differences unchanged,
so the box value is retained throughout.

The quantity $\dH$ is a static total-energy difference at $0$~K: it
contains no vibrational, configurational or thermal term, and the symbol
is kept for consistency with the hydride literature although it is not a
measured enthalpy. The zero-point correction is evaluated separately in
Sec.~\ref{sec:phon}; when it is included, the values in
Table~\ref{tab:dh} rise by $0.132$--$0.162$~eV/H, but only where the
H-local modes were evaluated: $c=1/2$ and $c=1/4$ at $0$ and
$\pm4\,\%$ (the $\Oz$ rows included). The V-sublattice term entering
that total is evaluated in the 3-atom cell and estimated, at the lower end
of the range, for the 4-atom cell (Sec.~\ref{sec:phon}). For $c=1/8$ and for $\pm2$, $\pm6\,\%$ the local
modes were not computed, and those entries are quoted without a
vibrational correction.

At $c=1/4$ (Fig.~\ref{fig:sites}a) T is the lower of the three
geometries at every strain, but at $-6\,\%$ it is degenerate with the
constrained $\Oz$ ($\Delta E^{\ddagger}=0.000$~eV, i.e.\ zero within the
$0.1$~meV output precision of the tabulated energies) rather than strictly below it. The curve is non-monotonic:
$\dH({\Tsite})$ rises from $-0.492$ to $-0.479$~eV/H between $-6$ and
$-4\,\%$, then falls to $-0.549$~eV/H at $0\,\%$ and to $-0.624$~eV/H at
$+6\,\%$. This is not a numerical artefact; it reflects the drift of the
relaxed H position discussed in Sec.~\ref{sec:why}. $\Ox$ varies
smoothly from $+1.060$ to $-0.299$~eV/H and crosses zero at
$+1.6\,\%$; the constrained $\Oz$ crosses zero at $+3.9\,\%$, so $\Ox$
overtakes it at about $+2.7\,\%$. At $c=1/2$ (Fig.~\ref{fig:sites}b) T is
the lowest site over the whole range, $\Oz$ crosses zero at
$-1.7\,\%$ and $\Ox$ at $+1.6\,\%$; the two octahedral curves are
degenerate at $0\,\%$ ($+0.160$~eV/H) and $\Ox$ lies below $\Oz$ at all
tensile strains.

The same data as a constrained-saddle energy
$\Delta E^{\ddagger}=\dH(\Oz^{\rm sym})-\dH({\Tsite})$, i.e.\ the
maximum along the symmetric T$\to$$\Oz$ line, are plotted in
Fig.~\ref{fig:sites}c and listed in Table~\ref{tab:dh}. We keep the
symbol $\Delta E^{\ddagger}$ because it is the barrier any
symmetry-restricted total-energy comparison returns, but it is an upper
bound to the minimum-energy-path barrier (Sec.~\ref{sec:saddle}), not
the MEP height itself. It
grows approximately linearly with tension: a least-squares fit over
$-6$ to $+6\,\%$ gives $+0.129$~eV per $1\,\%$ for $c=1/2$
($R^2=0.98$, residuals up to $0.11$~eV) and $+0.070$~eV per
$1\,\%$ for $c=1/4$ ($R^2=0.97$, residuals up to $0.09$~eV), so the
linearity is descriptive rather than exact, and it vanishes when
compression reaches $-6\,\%$ for the 4-atom cell. At $c=1/2$ it remains
finite ($0.063$) at $-6\,\%$, most likely because the 2-atom cell
cannot accommodate the out-of-plane expansion that accompanies the
T$\to$$\Oz$ approach.

Table~\ref{tab:dh} tabulates the underlying numbers, and
Fig.~\ref{fig:sites}d shows the quantity that explains the
non-monotonic T curve: the relaxed fractional $y$ coordinate of H. At
$c=1/2$ it moves from $0.324$ at $-6\,\%$ to $0.210$ at $+6\,\%$,
passing the ideal T value $0.25$ only near zero nominal strain. At
$c=1/4$ the drift is stronger ($0.450$ at $-6\,\%$), and at $c=1/8$ H
sits at $y=0.472$ under $-6\,\%$, i.e.\ already at the octahedral
position. This drift is the structural signature of the merging
discussed in Sec.~\ref{sec:window}.

\begin{table}[t]
\centering
\caption{Relaxed formation energy $\dH$ (eV/H) versus biaxial strain.
$c=1/4$ refers to the 4-atom cell, $c=1/2$ to the 2-atom cell,
$c=1/8$ to the 8-atom cell; the labels count V atoms, so the cells
contain 3, 5 and 9 atoms once H is included. The $\Oz$ entry is the
symmetry-constrained (saddle) value: the three H coordinates are frozen
at the ideal octahedral position, while all V atoms relax in a cell held
fixed at the imposed in-plane strain and axial ratio (protocol 2 of
Sec.~\ref{sec:methods}), i.e.\ in the same cell as the $\Tsite$ entry; it is an upper
bound to the barrier of the symmetric T--$\Oz$ slice, not a free-standing
$\Oz$ minimum. The T and $\Ox$ entries have every coordinate relaxed
(protocol 1). A fully relaxed $\Oz$-started geometry collapses into the
T minimum (Table~\ref{tab:c18}).
$\Delta E^{\ddagger}$ is the difference between these two entries, i.e.\
the constrained-saddle energy and an upper bound to the minimum-energy-path
barrier, not the MEP height.}
\label{tab:dh}
\begin{tabular}{lccccccc}
\toprule
 & $-6\,\%$ & $-4\,\%$ & $-2\,\%$ & $0\,\%$ & $+2\,\%$ & $+4\,\%$ & $+6\,\%$\\
\midrule
$\dH({\Tsite})$, $c=1/4$ & $-0.492$ & $-0.479$ & $-0.507$ & $-0.549$ & $-0.586$ & $-0.612$ & $-0.624$\\
$\dH({\Ox})$, $c=1/4$   & $+1.060$ & $+0.711$ & $+0.407$ & $+0.156$ & $-0.040$ & $-0.191$ & $-0.299$\\
$\dH({\Oz}^{\rm sym})$, $c=1/4$ & $-0.492$ & $-0.450$ & $-0.378$ & $-0.276$ & $-0.146$ & $+0.008$ & $+0.182$\\
$\Delta E^{\ddagger}$, $c=1/4$ (eV/H) & $0.000$ & $0.029$ & $0.128$ & $0.273$ & $0.439$ & $0.620$ & $0.806$\\
\midrule
$\dH({\Tsite})$, $c=1/2$ & $-0.310$ & $-0.361$ & $-0.429$ & $-0.491$ & $-0.543$ & $-0.583$ & $-0.595$\\
$\dH({\Oz}^{\rm sym})$, $c=1/2$ & $-0.247$ & $-0.159$ & $-0.025$ & $+0.160$ & $+0.391$ & $+0.669$ & $+1.001$\\
$\dH({\Ox})$, $c=1/2$   & $+1.063$ & $+0.708$ & $+0.405$ & $+0.160$ & $-0.036$ & $-0.188$ & $-0.290$\\
$\Delta E^{\ddagger}$, $c=1/2$ (eV/H) & $0.063$ & $0.202$ & $0.403$ & $0.651$ & $0.934$ & $1.251$ & $1.596$\\
\midrule
$\dH({\Tsite})$, $c=1/8$ & $-0.575$ & $-0.559$ & $-0.559$ & $-0.575$ & $-0.601$ & $-0.619$ & $-0.632$\\
\bottomrule
\end{tabular}
\end{table}

\subsection{Why $\Oz$ is not the ground state: the role of relaxation}
\label{sec:why}

The central claim of several earlier studies is that compression
stabilises $\Oz$. Our data confirm that this holds for \emph{unrelaxed}
geometries and fails once the lattice is allowed to respond.

\begin{figure}[t]
\centering
\includegraphics[width=0.95\textwidth]{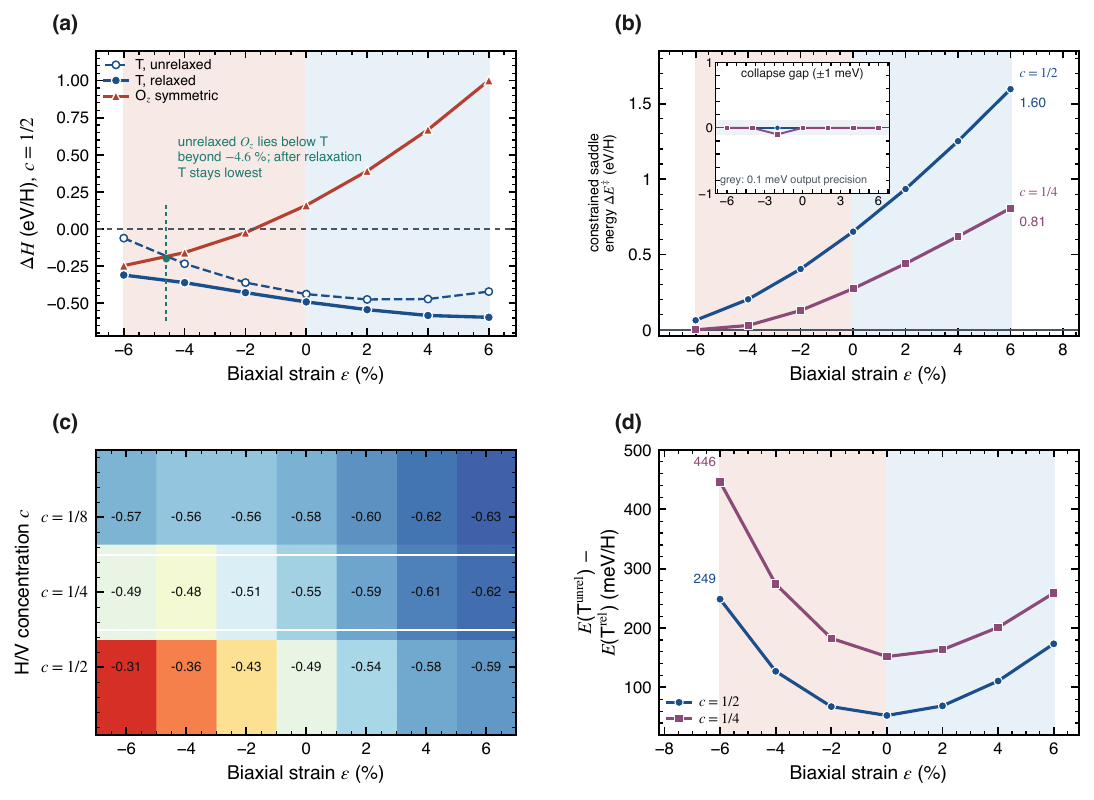}
\caption{Why $\Oz$ is not the ground state. (a) $c=1/2$: unrelaxed T
(open) versus relaxed T, compared with the $\Oz$ saddle. The unrelaxed
curves cross near $-4.6\,\%$, the relaxed ones do not. (b) Barrier
$\Delta E^{\ddagger}$ between the T minimum and the symmetry-constrained
$\Oz$ saddle (lines) for the $c=1/2$ and $c=1/4$ cases; the inset gives
the collapse gap, i.e. the energy difference between the T-started and
the $\Oz$-started relaxed geometries, on a $\pm1$~meV scale, where the
grey band marks the $0.1$~meV output precision of the tabulated energies; the
residuals lie inside that band and are therefore evidence that both
paths end in the same geometry, not a measurable splitting. (c) Heat map of $\dH({\Tsite})$ over strain and
concentration, in eV/H (each cell is annotated, so the colour scale
runs from $-0.66$ to $-0.27$~eV/H). (d) Energy gained by relaxing the T-site geometry in meV, which is
largest where H drifts along $y$.}
\label{fig:ground}
\end{figure}

Figure~\ref{fig:ground}a compares, for $c=1/2$, the formation energies
of the unrelaxed H position (open symbols) with those obtained after
relaxation (filled symbols). The unrelaxed curves do cross: at
$-6\,\%$ the unrelaxed T value is $-0.062$~eV/H while $\Oz$ is
$-0.247$~eV/H, so that beyond about $-4.6\,\%$ the octahedral site appears
lower. After relaxation the crossing disappears: $\dH({\Tsite})=
-0.310$~eV/H and $\dH({\Oz}^{\rm sym})=-0.247$~eV/H at $-6\,\%$, a
difference of $0.063$/H that keeps T lowest.

Two quantities explain why. First, relaxing the T-site geometry lowers
the energy by $53$~meV at $0\,\%$ and by $249$~meV at $-6\,\%$ for
$c=1/2$, and by $152$ and $446$~meV for $c=1/4$
(Fig.~\ref{fig:ground}d); this term is absent in any rigid-lattice
comparison and it is largest precisely where the unrelaxed curves cross.
Second, the $\Oz$-symmetric geometry is not a minimum: relaxing it
without the symmetry constraint lowers the energy by $0.063$ at
$-6\,\%$ and $1.596$~eV at $+6\,\%$ for
$c=1/2$, and $0.000$ and $0.806$~eV for $c=1/4$
(Fig.~\ref{fig:ground}b), and this release energy equals the barrier
because the two endpoints of that relaxation are the same pair of
geometries used to define the barrier; it is a statement about the
endpoints, not an independent measurement of the barrier.
The energy difference between the two relaxation paths (starting at T
and at $\Oz$) is not resolved as a physical quantity: it is at or below
$0.1$~meV at every strain for $c=1/2$ and $c=1/4$, i.e.\ within the
output precision of the tabulated energies, and between $-0.001$ and $+0.007$~meV for
$c=1/8$ at the three strains where both paths were followed. These
residuals are numerically
resolved in the total energies but lie far below the $\sim10$~meV
numerical uncertainty of Sec.~\ref{sec:methods}, so they should be read
as evidence that the two paths end in the same geometry rather than as
a physical gap (Fig.~\ref{fig:ground}b, inset).

Figure~\ref{fig:ground}c summarises the relaxed T-site energies as a
heat map over strain and concentration. The T-site energy is negative
throughout, the strain dependence is monotonic for
$c=1/2$ but not for $c=1/4$ or $c=1/8$, which both pass through a
shallow maximum near $-2$ to $-4\,\%$, and the concentration
dependence is weak at $0\,\%$ ($-0.49$ to $-0.58$~eV/H) and strong at
$-6\,\%$ ($-0.31$ to $-0.58$~eV/H).

\subsection{Saddle character, soft mode, and the migration path}
\label{sec:saddle}

The $\Oz$ site of bcc V is a stationary point of the potential energy,
not a minimum. Its $\Gamma$ spectrum in the 4-atom cell contains a
two-fold degenerate imaginary $E_u$ mode at $-816$~cm$^{-1}$
(Fig.~\ref{fig:phon}b; negative frequencies denote imaginary modes, i.e.\ negative $\omega^2$, and we quote their magnitude), together with a further degenerate pair at
$-88.9$ and a single
mode at $-39.9$~cm$^{-1}$ that involve mainly the V lattice. At the T site of the same cell the
acoustic-like modes are slightly imaginary as well ($-33$ to
$-19$~cm$^{-1}$); they do not involve H, shrink by an order of
magnitude in the 2-atom cell ($-4.8$~cm$^{-1}$), and are not considered
further. The instability is
thus not a small numerical detail.

Because the leading unstable direction is two-fold degenerate, $\Oz$ is
a \emph{second-order} saddle: it is not a transition state of index one,
and a path constrained to pass through it is not, in general, the
minimum-energy path (MEP). Two consequences follow. First, the barrier
quoted here is the maximum along the symmetric T$\to$$\Oz$$\to$T line;
since that line is a legitimate path, its maximum is an upper bound to
the MEP barrier, but the MEP may lie lower by an amount we have not
determined, because locating it would require a path search in which the
band is displaced along the second unstable direction --- a calculation
we did not perform. Second, the degeneracy implies several equivalent
escape directions per $\Oz$ site, which may matter for diffusion
anisotropy (a full migration-network analysis is beyond the present
scope).

The NEB run (Fig.~\ref{fig:hh}c) used the relaxed T geometry as both
end points and the $\Oz$ geometry as the initial guess for image 3,
without displacing the band sideways. It
converged in 26 ionic steps to an activation energy of
$0.6508$~eV in both directions, with a path length of $1.74$~\ang{}
($0.87$~\ang{} per T$\to$$\Oz$ leg) and image energies of $+0.235$, $+0.651$ and $+0.235$~eV relative to the
minima. The agreement with the static value $0.6508$~eV is better than
$0.1$~meV; because the central image is the $\Oz$ geometry itself, this
agreement is a consistency check --- it shows that the band does not
drift off the constrained saddle and that the forward and reverse
barriers are equal (as the symmetry of the two wells requires) --- but
it does not establish the height or the uniqueness of the barrier. The
$0.05$~eV/\AA{} threshold of the run is a stopping criterion, not an
energy resolution, and we do not use it to support meV-level accuracy.

\subsection{H--H interaction and concentration dependence}
\label{sec:hh}

\begin{figure}[t]
\centering
\includegraphics[width=0.95\textwidth]{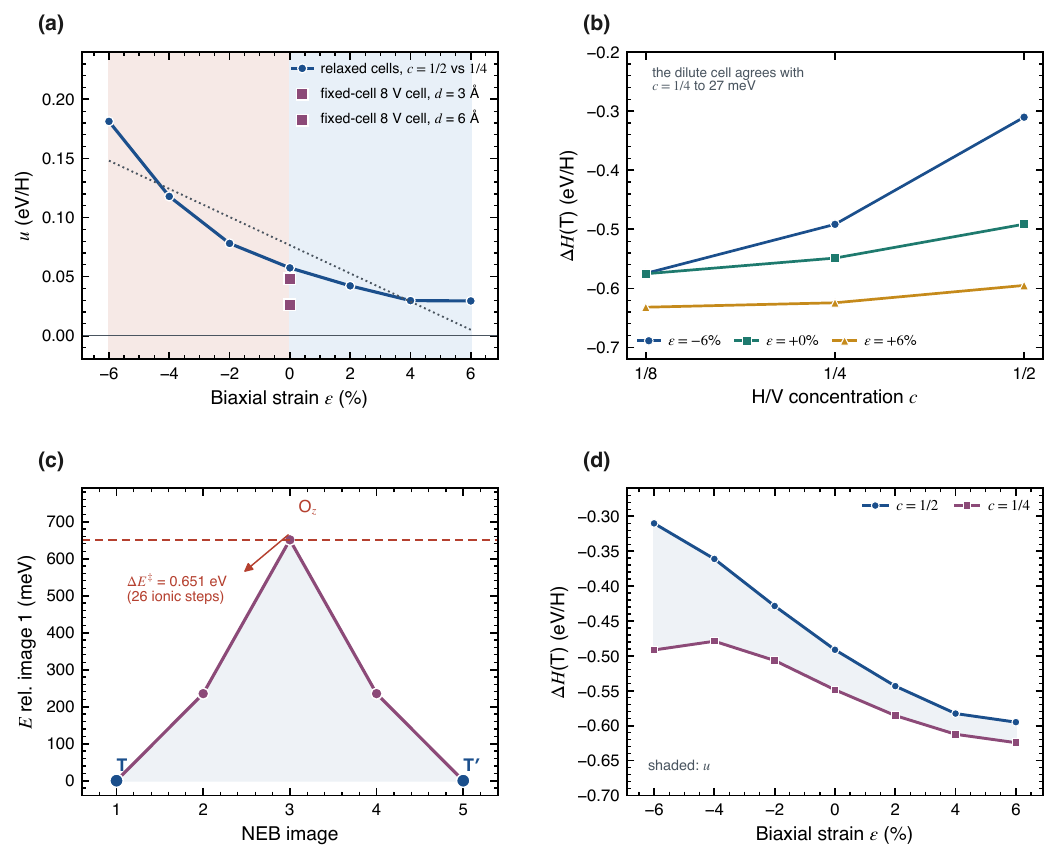}
\caption{Concentration dependence and migration path.
(a) Repulsive interaction $u=\dH(c{=}1/2)-\dH(c{=}1/4)$ versus strain;
squares are fixed-cell 8-atom cells at zero strain ($d=3$ and $6$~\ang{});
the dotted line is a linear fit to the relaxed values.
(b) $\dH({\Tsite})$ versus concentration at $-6$, $0$ and $+6\,\%$; the
8-atom cell agrees with $c=1/4$ to $27$~meV at zero strain, which is the
largest systematic error of the dataset rather than a dilute limit.
(c) NEB energy profile for T$\to$$\Oz$$\to$T at $0\,\%$
($c=1/2$, five images): the barrier is $0.651$ in both directions and
the central image is the static $\Oz$ geometry, so this is a consistency
check of the path rather than an independent barrier measurement. (d) The same concentration
separation plotted as a shaded band, showing that $u$ falls under
tension.}
\label{fig:hh}
\end{figure}

At finite concentration the formation energy contains a repulsive
H--H term. We define it as
\begin{equation}
u=\dH({\Tsite},c=1/2)-\dH({\Tsite},c=1/4),
\end{equation}
the energy cost of doubling the H concentration from $c=1/4$ to
$c=1/2$. Figure~\ref{fig:hh}a shows that $u$ falls
from $0.181$~eV/H at $-6\,\%$ to $0.029$~eV/H at $+6\,\%$, with a nearly
linear strain dependence of $-0.012$~eV/H per $1\,\%$. Two fixed-cell
calculations at zero strain, in which the lattice vectors were held
fixed while all internal coordinates (V and H) were relaxed,
give $u=0.048$~eV/H at $d=3$~\ang{} and $u=0.026$~eV/H at
$d=6$~\ang{}. Both are comparable to, but below, the fully relaxed value
($0.057$~eV/H at $0\,\%$). The two protocols are not equivalent --- the
relaxed $u$ compares $c=1/2$ with $c=1/4$ in different cells, whereas the
fixed-cell $u$ compares $2$H with $1$H in the same 8-atom cell --- so their
difference should not be read as a quantitative elastic/electronic
decomposition; it shows only that a substantial repulsion survives when
cell-shape relaxation is suppressed. The two fixed-cell values differ by
$0.022$~eV/H, which isolates the distance dependence of the direct
H--H repulsion at fixed concentration.

Figure~\ref{fig:hh}b shows $\dH({\Tsite})$ versus concentration at
$-6$, $0$ and $+6\,\%$. At $-6\,\%$ the 8-atom cell gives
$-0.575$~eV/H, the 4-atom cell $-0.492$~eV/H and the 2-atom cell
$-0.310$~eV/H; at $+6\,\%$ the three values are $-0.632$, $-0.624$ and
$-0.595$~eV/H. The spread shrinks from $0.26$~eV/H under compression to
$0.04$~eV/H under tension, consistent with the softer out-of-plane
response of the expanded lattice.

Table~\ref{tab:u} collects the values. Note that $u$ is not a bare
monopole--monopole interaction: the Löwdin charge on H is
$1.14$--$1.18\,e$ (Sec.~\ref{sec:pdos}), an excess of only about
$0.15\,e$, and the repulsion is screened by the V $d$ electrons and
dressed by the elastic response of the lattice.

\begin{table}[t]
\centering
\caption{Repulsive H--H interaction $u$ (eV/H) from relaxed cells and
from fixed-cell 8-atom cells at $0\,\%$ strain (lattice vectors fixed,
V and H internal coordinates relaxed), which suppress the cell-shape part
of the interaction:
$u=0.048$ at $d=3$~\ang{}
and $u=0.026$ at $d=6$~\ang{}.}
\label{tab:u}
\begin{tabular}{lccccccc}
\toprule
$\varepsilon$ & $-6\,\%$ & $-4\,\%$ & $-2\,\%$ & $0\,\%$ & $+2\,\%$ & $+4\,\%$ & $+6\,\%$\\
\midrule
$u$ (relaxed) & $0.181$ & $0.118$ & $0.078$ & $0.057$ & $0.042$ & $0.030$ & $0.029$\\
\bottomrule
\end{tabular}
\end{table}

\subsection{Electronic structure}
\label{sec:pdos}

\begin{figure}[t]
\centering
\includegraphics[width=0.95\textwidth]{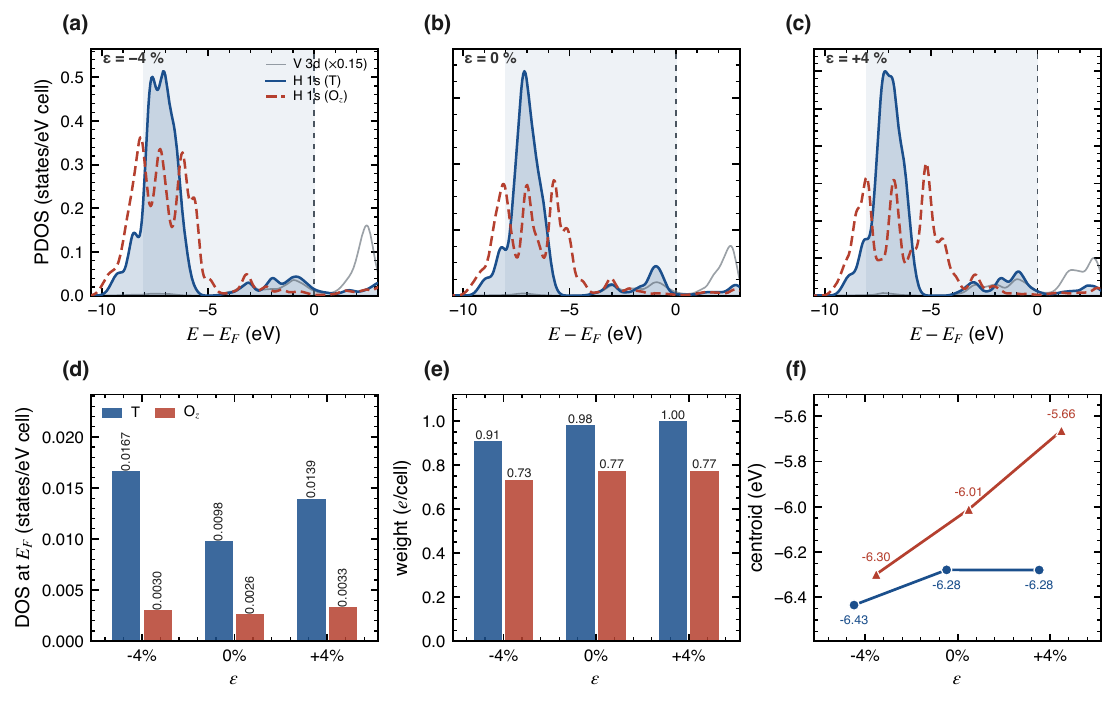}
\caption{Projected density of states of H at T and at $\Oz$.
(a)--(c) H $1s$ and V $3d$ contributions at $-4$, $0$ and $+4\,\%$, in
states/eV\,cell; the shaded region is the occupied part below $E_F$. (d) H $1s$
DOS at $E_F$ (states/eV\,cell), (e) integrated weight between $-8$ and $0$~eV
(in electrons per cell), and (f) centroid of the H $1s$ resonance (eV).}
\label{fig:pdos}
\end{figure}

The site preference also shows up in the projected density of states
(Fig.~\ref{fig:pdos}). This subsection is ancillary: it characterises
the electronic environment of the two sites but is not used to decide
which one is preferred, and nothing here constrains the energetics of
Sec.~\ref{sec:sites}. The H $1s$ resonance lies $5.7$--$6.4$~eV below
$E_F$ and is essentially fully occupied; its integrated weight between
$-8$ and $0$~eV is $0.907$ ($\Tsite$) versus $0.733$ ($\Oz$) at
$-4\,\%$, and $0.998$ versus $0.772$ at $+4\,\%$. The DOS at the Fermi
level is small in all cases (Table~\ref{tab:pdos}) --- $0.0098$ ($\Tsite$) and $0.0026$
($\Oz$) states/eV\,cell at $0\,\%$, rising to $0.0167$ and $0.0030$ at
$-4\,\%$ --- so the H $1s$ spectral weight at $E_F$ is small and the
ordering cannot be explained by band filling alone. We do not infer
transport from this: the conductivity also depends on the Fermi
velocity, the scattering rate and the spatial extent of the states, none
of which is contained in a projected DOS.

The Löwdin charge on H is $1.163$ ($\Tsite$, $-4\,\%$), $1.178$
($0\,\%$) and $1.184$ ($+4\,\%$); at $\Oz$ the values are $1.150$,
$1.148$ and $1.142$. The T site therefore carries slightly more anionic
character, which correlates with its larger $1s$ weight below $E_F$ and
with the fourfold, rather than sixfold, V coordination of the tetrahedral
environment; both descriptors depend on the projection and partitioning
scheme, so we present them as descriptive correlations rather than as
an explanation of the site ordering. A three-way density difference,
$\rho(\mathrm{V_2H})-\rho(\mathrm{V_2})-\rho(\mathrm{H})$, evaluated in
the 2-V cell at the calculated equilibrium constant
($a=2.957$~\ang{}) with H at the ideal T position supports this reading:
the redistribution is dominated by the accumulation on the H sphere
(peak $0.11$~$e$~\AA$^{-3}$), while along the four H--V lines the
bond-midpoint difference ($0.9$--$1.4$~\ang{} from H) stays below
$7\times10^{-3}$~$e$~\AA$^{-3}$, more than an order of magnitude smaller;
there is thus no pronounced bond-direction build-up.

\begin{table}[t]
\centering
\caption{Projected H $1s$ quantities from relaxed structures: DOS at
$E_F$ (states/eV\,cell, one H per cell, spin-restricted and without a
spin sum), integrated weight between $-8$ and $0$~eV, and
centroid (eV). The integrated weight is in electrons per cell. The
self-consistent field was computed on an $8\times8\times8$ mesh; the
projector uses the relaxed geometry.}
\label{tab:pdos}
\begin{tabular}{lcccccc}
\toprule
 & \multicolumn{2}{c}{DOS at $E_F$} & \multicolumn{2}{c}{weight $[-8,0]$~eV} & \multicolumn{2}{c}{centroid (eV)}\\
\cmidrule(lr){2-3}\cmidrule(lr){4-5}\cmidrule(lr){6-7}
$\varepsilon$ & $\Tsite$ & $\Oz$ & $\Tsite$ & $\Oz$ & $\Tsite$ & $\Oz$\\
\midrule
$-4\,\%$ & $0.0167$ & $0.0030$ & $0.907$ & $0.733$ & $-6.434$ & $-6.298$\\
$0\,\%$   & $0.0098$ & $0.0026$ & $0.979$ & $0.774$ & $-6.279$ & $-6.011$\\
$+4\,\%$  & $0.0139$ & $0.0033$ & $0.998$ & $0.772$ & $-6.280$ & $-5.664$\\
\bottomrule
\end{tabular}
\end{table}

\subsection{Vibrational contribution}
\label{sec:phon}

Zero-point energy (ZPE) is computed from the three high-frequency H
modes of the 2-atom cell, $\sum_i\hbar\omega_i/2$, with the mass of H
or D. At $0\,\%$ strain the $\Gamma$-only values are
$\mathrm{ZPE_H}=0.2852$~eV and $\mathrm{ZPE_D}=0.2017$~eV, i.e.\
$\Delta\mathrm{ZPE}=0.0835$~eV. Sampling the $2\times2\times2$ mesh gives
$0.2842$~eV ($\Delta\mathrm{ZPE}=0.0832$~eV), $1$~meV lower. We do not
claim that this is a weighted Brillouin-zone integral: the points were
combined without star multiplicities, whereas a $2\times2\times2$
Monkhorst--Pack set in this cubic cell reduces to four irreducible points
carrying weights $\tfrac18,\tfrac38,\tfrac38,\tfrac18$.
Because the entire mesh effect is $1$~meV --- an order of magnitude below
the $10$~meV resolution of Sec.~\ref{sec:methods} --- we quote
$\Gamma$-only values for $\pm4\,\%$ and carry $\pm1$~meV as the residual
mesh uncertainty; no quantity in this paper is sensitive to the weighting
(Table~\ref{tab:zpe}). The corresponding H modes are $1209$ and
$1696$~cm$^{-1}$ (the latter two-fold degenerate).

\begin{figure}[t]
\centering
\includegraphics[width=0.95\textwidth]{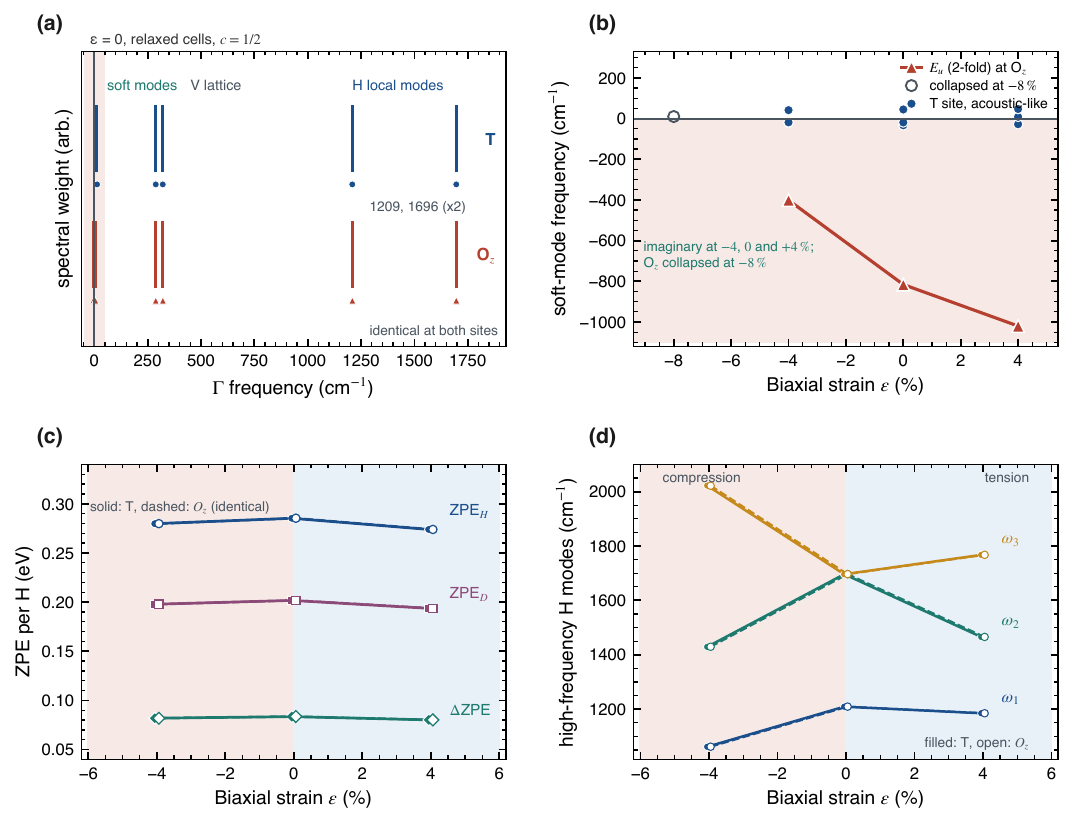}
\caption{Vibrational properties. (a) $\Gamma$ spectrum of the relaxed
2-atom cell at $0\,\%$: the H local modes ($1209$ and $1696$~cm$^{-1}$,
the latter two-fold). The spectrum shown for $\Oz$ is that of the
$\Oz$-start geometry, which relaxes into the T well and therefore
reproduces the T spectrum; the spectrum of the constrained saddle --
with its hardened stretch and its two imaginary $E_u$ modes -- is
reported in Table~\ref{tab:zpebar}. Neither spectrum has a
sizeable imaginary mode (the lowest is $-4.8$~cm$^{-1}$). The $E_u$
instability of the constrained $\Oz$ site is shown in (b). (b) Soft modes of the 4-atom cell ($c=1/4$): the $E_u$ mode of
$\Oz$ at $-1020$ ($+4\,\%$), $-816$ ($0\,\%$) and $-401$~cm$^{-1}$
($-4\,\%$); the open symbol at $-8\,\%$ marks the collapsed structure,
which has no such mode.  (c) ZPE and
$\Delta$ZPE versus strain for T and $\Oz$; the two curves coincide
because both refer to the relaxed geometry, and do not represent the
constrained saddle. (d) High-frequency H modes: the singlet softens and
the doublet splits with tension.}
\label{fig:phon}
\end{figure}

Under strain the singlet and the doublet separate and their lower
members soften: at $+4\,\%$ the modes are $1185$, $1466$ and
$1767$~cm$^{-1}$ ($\Delta$ZPE $=0.0802$~eV), while at $-4\,\%$ they are
$1062$, $1429$ and $2022$~cm$^{-1}$ ($\Delta$ZPE $=0.0819$~eV)
(Fig.~\ref{fig:phon}c,d).

The vibrational spectrum of the constrained $\Oz$ geometry is different,
and it matters for the barrier. In the 4-atom cell the H stretch at
$\Oz$ hardens to $2580$~cm$^{-1}$, because the two V neighbours at
$0.50\,a$ are closer than the four at $0.56\,a$ that surround T, while
the two transverse H modes are precisely the $E_u$ pair, which is
imaginary ($-816$~cm$^{-1}$) and is omitted from the zero-point sum in
the transition-state convention. Five of the fifteen modes of the cell
are unstable (the $E_u$ pair at $-816$, a second $E_u$ pair at $-88.9$
and one $A_{2u}$ mode at $-39.9$~cm$^{-1}$); summing the remaining ten
real modes gives $\mathrm{ZPE}=0.281$~eV at $\Oz$ against $0.385$~eV at T
(Table~\ref{tab:zpebar}); the V-dominated part cancels to $4$~meV, so
the whole difference is carried by the H local modes ($0.160$ against $0.260$~eV). Under the usual
transition-state convention, which omits the unstable modes, the barrier
is lowered by $0.082$--$0.104$~eV, i.e.\ to $0.169$~eV at $0\,\%$ and
$0.531$~eV at $+4\,\%$ for $c=1/4$. Counting the unstable modes as
$|\omega|$ instead reverses the correction, to $+0.01$ to $+0.04$~eV
(Table~\ref{tab:zpebar}). At $-4\,\%$ the static value is $0.029$~eV,
smaller than the correction itself, so the same procedure would return a
negative number ($-0.053$~eV); we list it in Table~\ref{tab:zpebar} only
to document that the procedure has broken down, and we do not report it
as a barrier anywhere. Because $\Oz$ has two unstable directions, no
single convention is the right one, and we therefore do not add the ZPE
to the barriers: the values of Table~\ref{tab:dh} are static, with a
vibrational uncertainty of $\pm0.1$~eV. What is settled is the scale. At
$-4\,\%$, where the static barrier is only $0.029$~eV, that uncertainty
exceeds the barrier itself, so the two geometries are degenerate once
vibrations are included and we do not claim a resolvable site preference
below $-4\,\%$. Because the correction is nearly strain-independent, the
strain trend of the barrier is unaffected either way.

The $\Oz$-start geometry used in Fig.~\ref{fig:phon}(a,c) relaxes into
the T well, so its spectrum is the T spectrum; it is included for
completeness and must not be read as the spectrum of the constrained
saddle.

For free H$_2$ the relaxed bond length is $d=0.7594$~\ang{} with
$E=-2.29235$~Ry; the local curvature at $d\pm0.01$~\ang{} gives a force
constant of $536.5$~N~m$^{-1}$ and $\omega=4251$~cm$^{-1}$, hence
$\mathrm{ZPE_H}=0.2635$~eV, $\mathrm{ZPE_D}=0.1863$~eV and
$\Delta$ZPE $=0.0772$~eV \emph{per molecule}, i.e.\ $0.0386$~eV per
absorbed H. (A parabola fitted to all seven scanned
separations, $0.68$--$0.80$~\ang{}, is biased by the Morse-like
asymmetry --- it gives $d=0.7605$~\ang{} and $611.6$~N~m$^{-1}$ --- and
is not used for the zero-point energy.)
The isotope shift of the absorption energy is therefore
\begin{equation}
\Delta H({\rm H})-\Delta H({\rm D})
=\Delta\mathrm{ZPE}-\tfrac12\Delta\mathrm{ZPE_{H_2}}
=0.0832-0.0386=0.0446~\text{eV/H},
\end{equation}
with $0.0433$ and $0.0416$~eV/H at $-4$ and $+4\,\%$: D is bound more
strongly than H by about $45$~meV/H. The factor $\tfrac12$ is essential,
because each absorbed atom corresponds to half a molecule; comparing
$0.083$ with the full molecular difference instead gives $0.006$~eV,
which is too small by a factor of about seven. This is the same quantum
origin as the unusually large isotope effect of H diffusion in
bcc metals~\citep{dyer2005,rogan1994}.

The absolute formation energy is
\begin{equation}
\Delta\mathrm{ZPE}^{\rm abs}
=\mathrm{ZPE_H}^{\rm loc}
+\big[\mathrm{ZPE}_{\rm V}^{\rm loaded}-\mathrm{ZPE}_{\rm V}^{\rm pristine}\big]
-\tfrac12\mathrm{ZPE}_{\rm H_2},
\end{equation}
i.e.\ the local H modes of the loaded cell, the change of the V-sublattice
zero-point energy with respect to the hydrogen-free reference, and half of
the molecular value ($0.132$~eV/H). The local-mode term is
$0.260$--$0.285$~eV/H depending on the cell. The reference term was
computed rather than assumed: finite displacements of one V atom by
$0.02$~\AA{} in the pristine 2-atom cell give $\omega_x=\omega_z=254.1$,
$260.3/299.6$ and $241.6/217.1$~cm$^{-1}$ at $0$, $-4$ and
$+4\,\%$, i.e.\ $\mathrm{ZPE_V}=0.047$, $0.051$ and $0.043$~eV per cell,
against $0.056$, $0.055$ and $0.051$~eV for the six V-dominated modes of
the loaded cell. The difference is $+9$, $+4$ and $+7$~meV/H, so the
V sublattice adds $3$--$6\,\%$ of the shift. Explicitly, the 4-atom cell
gives $0.260-0.132+0.004=0.132$~eV/H and the 3-atom cell
$0.285-0.132+0.009=0.162$~eV/H, so Table~\ref{tab:dh} rises by
$0.132$--$0.162$~eV/H rather than by the local-mode value alone. (The
$4$~meV used for the 4-atom cell is the lower end of the $4$--$9$~meV
range; that cell's V term was not computed.) The correction is evaluated
at $0$ and $\pm4\,\%$ for $c=1/2$ and $c=1/4$ only. Its strain
dependence over that window is small (the H modes move between $1062$ and
$2022$~cm$^{-1}$, i.e.\ $\pm12$ of the local-mode energy), so we expect
$\pm0.02$~eV/H at the intermediate points and at $c=1/8$, but that is an
assumption, not a result: no local-mode ZPE is computed there. The
residual uncertainty of this term is of the same few-meV order, well below
the $24$~meV by which the local-mode term differs between the 2- and
4-atom cells; that $24$~meV is itself comparable with the $27$~meV
cell-size difference, so all formation energies are quoted without ZPE and
the correction is given separately.

\begin{table}[t]
\centering
\caption{Zero-point energies (eV per H) at $c=1/2$ from the three
high-frequency modes; the $0\,\%$ row includes the $2\times2\times2$
$q$-mesh correction, while the $\pm4\,\%$ rows are $\Gamma$-only.
$\Delta$ZPE is the solid-state H/D difference; the molecular difference
is $0.0772$~eV per molecule, i.e.\ $0.0386$~eV per absorbed H, and the
last column is the resulting isotope shift of the absorption energy,
$\Delta H({\rm H})-\Delta H({\rm D})$.}
\label{tab:zpe}
\begin{tabular}{lccccc}
\toprule
$\varepsilon$ & $\mathrm{ZPE_H}$ & $\mathrm{ZPE_D}$ & $\Delta$ZPE &
$\tfrac12\Delta$ZPE$_{\rm H_2}$ & $\Delta H({\rm H})-\Delta H({\rm D})$ (eV/H)\\
\midrule
$-4\,\%$ & $0.280$ & $0.198$ & $0.082$ & $0.0386$ & $0.043$\\
$0\,\%$   & $0.284$ & $0.201$ & $0.083$ & $0.0386$ & $0.045$\\
$+4\,\%$  & $0.274$ & $0.194$ & $0.080$ & $0.0386$ & $0.042$\\
\bottomrule
\end{tabular}
\end{table}

\begin{table}[t]
\centering
\caption{Zero-point energy (in eV per cell) of the four-atom cell ($c=1/4$,
$\Gamma$-only; the ten real modes out of the fifteen) at the T minimum and at the
constrained $\Oz$ saddle.
Two conventions are given for the saddle, because it has two imaginary
modes: omitting them (the usual transition-state convention, columns 3
and 4) or counting them as $|\omega|$ (columns 5 and 6). The last column
gives the constrained-saddle energy after the first convention. The sign
of the correction is not determined, so this quantity carries a
vibrational uncertainty of $\pm0.1$~eV. At $-4\,\%$ the correction
exceeds the static value and the result is marked with a dagger: a
negative number there is not a barrier but the signature that the
harmonic single-configuration treatment has broken down, and we do not
use it as an energy difference.}
\label{tab:zpebar}
\small
\begin{tabular}{lcccccc}
\toprule
$\varepsilon$ & ZPE (T) & ZPE ($\Oz$) & $\Delta$ZPE &
ZPE ($\Oz$)$_{|\omega|}$ & $\Delta$ZPE & $\Delta E^{\ddagger}$: static $\to$ ZPE$_{\rm real}$ (eV/H)\\
\midrule
$-4\,\%$ & $0.360$ & $0.278$ & $-0.082$ & $0.334$ & $-0.029$ & $0.029 \to -0.053^{\dagger}$\\
$0\,\%$   & $0.385$ & $0.281$ & $-0.104$ & $0.396$ & $+0.007$ & $0.273 \to 0.169$\\
$+4\,\%$  & $0.383$ & $0.294$ & $-0.089$ & $0.427$ & $+0.042$ & $0.620 \to 0.531$\\
\bottomrule
\end{tabular}
\end{table}

\subsection{Cell-size and concentration convergence}
\label{sec:conc}

The 8-atom cell ($c=1/8$) is the lowest concentration of the $1\times1\times L$
series. It provides a finite-size comparison over the whole strain
series, not a dilute limit, and it does not establish the $c\to0$ behaviour. Its T-site
formation energy is $-0.575$, $-0.559$, $-0.559$, $-0.575$, $-0.601$,
$-0.619$ and $-0.632$~eV/H from $-6$ to $+6\,\%$ (Table~\ref{tab:c18}),
i.e.\ it shows a shallow plateau of $\sim16$~meV between $-4$ and
$-2\,\%$, where the relaxed H sits roughly half-way between the T and the
octahedral position ($y=0.38$ and $0.31$). Relative to the 4-atom cell,
the 8-atom cell is lower by $83$, $80$, $52$, $27$, $15$, $7$ and
$8$~meV/H across the series; the discrepancy is largest under compression,
because the 8-atom cell accommodates the out-of-plane expansion that the
4-atom cell suppresses.

This cell-size dependence is the largest systematic error of the dataset
and the reason why all concentration-dependent statements are made at
fixed cell size.

\begin{figure}[t]
\centering
\includegraphics[width=0.95\textwidth]{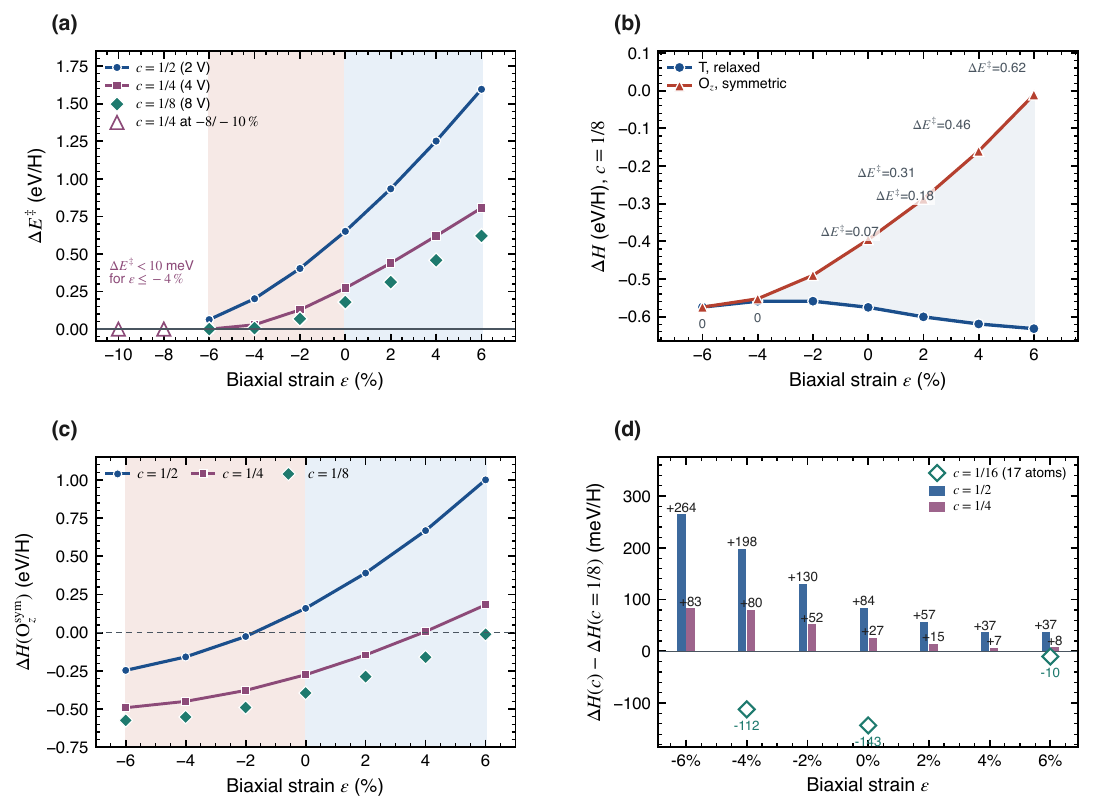}
\caption{Cell-size convergence. (a) Barrier versus strain for $c=1/2$,
$1/4$ and $1/8$, including the $-8$ and $-10\,\%$ points of the 4-atom
cell. (b) Eight-atom cell: T and constrained $\Oz$ energies and the
barrier. (c) Constrained $\Oz$ energy for the three concentrations.
(d) Deviation of the smaller cells (bars) and of the 17-atom cell
(open diamonds, three strains only) from the 8-atom cell ($c=1/8$), in
meV; this is the largest systematic error of the dataset and the reason
why all concentration-dependent statements are made at fixed cell size.}
\label{fig:conv2}
\end{figure}

In the 8-atom cell the relaxed $\Oz$ geometry collapses into T again:
the $\Oz$-started relaxation ends in the T minimum, and the energy
difference between the two paths is $-0.001$, $-0.001$ and
$+0.007$~meV at $-6$, $0$ and $+6\,\%$, i.e.\ below the $0.1$~meV
tabulation resolution (caption of Table~\ref{tab:c18}). The barrier of
the constrained saddle is $0.000$, $0.007$, $0.069$, $0.180$, $0.313$,
$0.459$ and $0.621$~eV along the series (Fig.~\ref{fig:conv2}b): it is
already below $70$~meV at $-2\,\%$ and vanishes at $-6\,\%$, and at
every strain it is smallest in the 8-atom cell and largest in the
2-atom cell (Fig.~\ref{fig:conv2}a).

Figure~\ref{fig:conv2}d makes the cell-size error explicit: relative to
the 8-atom cell, the 2-atom cell overestimates $\dH({\Tsite})$ by
$264$, $198$, $130$, $84$, $57$, $37$ and $37$~meV from $-6$ to
$+6\,\%$; the corresponding errors of the 4-atom cell are $83$, $80$,
$52$, $27$, $15$, $7$ and $8$~meV.
Cell-size errors of this size do not cancel in the barrier: the
constrained $\Oz$ saddle is a different object in each cell, and
$\Delta E^{\ddagger}$ falls from $0.651$ ($c=1/2$) to
$0.273$~eV ($c=1/4$) and $0.180$~eV ($c=1/8$) at zero strain
(Fig.~\ref{fig:conv2}a). We therefore report the barrier cell by cell and
quote $0.180$~eV as the constrained-saddle value of the 8-atom cell; it
is an estimate for a periodic array at $c=1/8$, not for an isolated H,
and no NEB was run in that cell. The $0.651$ value
checked by NEB refers to $c=1/2$ only.

A supercell extrapolation to $c\to0$ would require at least one further
cell size and, in view of the $83$~meV spread already present between
$c=1/4$ and $c=1/8$, it is the natural next step rather than something
a three-cell dataset can supply.

\paragraph{A 17-atom check.}
The cells above remove out-of-plane images only; the in-plane image
stays at $a$ in all of them. We therefore repeated three strains in a
$2\times2\times2$ supercell of the conventional cell (17 atoms,
$c=1/16$), which pushes the in-plane image out to $2a$, with the same
pseudopotentials, the $50$~Ry cutoff and the same $c/a$ protocol, and a
$2\times2\times2$ $k$ mesh. That $2^3$ mesh is sampling-equivalent to the
$4^3$ mesh of the 8-atom cell, because the supercell Brillouin zone is
half as wide in each direction, and the measured $k$-mesh sensitivity of
$\dH$ is $6$--$10$~meV (Table~S1), an order of magnitude
below the offsets discussed below. The relaxed minimum reached from T lies
$143$ and $112$~meV/H below the 8-atom value at $0$ and $-4\,\%$, but
$10$~meV/H \emph{above} it at $+6\,\%$ (Table~\ref{tab:c16}), the sign
being set by which cell is the reference. The two large offsets are an
order of magnitude above the $6$--$10$~meV $k$ sensitivity; the
$+6\,\%$ offset is inside it and is not resolvable by either cell, so
only $0$ and $-4\,\%$ constrain the cell-size trend: there the 8-atom
numbers are too shallow. If the residual interaction is the in-plane image this is the
expected signature, but the 17-atom cell changes the in-plane and the
out-of-plane image distances at once ($6$/$6$~\ang{} against
$3$/$12$~\ang{}), so the offset is a bound on the residual image error,
not its converged value; the $c=1/8$ series varies the out-of-plane
image only. At $-4\,\%$ the
T-started relaxation drifts to $y=0.242$, $94\,\%$ of the way from T
($0.125$) to $\Oz$ ($0.25$), so the T and $\Oz$ basins have already
merged, as they had at $-6\,\%$ in the 8-atom cell; the $-4\,\%$
column of Table~\ref{tab:c16} therefore compares merged minima, and the
$0\,\%$ and $+6\,\%$ columns, where both cells stay near the ideal T
($y=0.125$ and $0.0875$ against $0.268$ and $0.174$), are the clean
cell-size comparison.

The $\Ox$ relaxation is consistent in this cell: at $0\,\%$ a
relaxation started from $\Ox$ returns to the T minimum (energy equal to
the T value to $0.003$~meV), at $-4\,\%$ it comes to rest $0.18$~eV
above the lowest T minimum, on the strain-split T site along $z$, and
the H-fixed constrained $\Ox$ stays $0.22$, $0.56$ and $0.09$~eV above
the relaxed minimum at $0$, $-4$ and $+6\,\%$. $\Ox$ is therefore
nowhere a minimum; under tension it lies within $0.09$~eV of the relaxed
T minimum.

\begin{table}[!htbp]
\centering
\caption{17-atom ($2\times2\times2$, $c=1/16$) check at three strains,
compared with the 8-atom cell. $\dH$ is the relaxed formation energy of
the minimum reached from the T start; $\Ox^{\rm con}$ is the H-fixed
(symmetry-constrained) $\Ox$ value with the lattice relaxed. The
$-4\,\%$ column compares merged T--$\Oz$ minima, not pure T
geometries.}
\label{tab:c16}
\begin{tabular}{lccc}
\toprule
 & $0\,\%$ & $-4\,\%$ & $+6\,\%$\\
\midrule
$\dH({\Tsite})$, $c=1/16$ (eV/H) & $-0.718$ & $-0.671$ & $-0.622$\\
$\dH({\Tsite})$, $c=1/8$ (eV/H) & $-0.575$ & $-0.559$ & $-0.632$\\
offset $c=1/8-c=1/16$ (meV/H) & $143$ & $112$ & $-10$\\
\midrule
$\dH(\Ox^{\rm con})$, $c=1/16$ (eV/H) & $-0.496$ & $-0.114$ & $-0.537$\\
$\dH(\Ox^{\rm con})-\dH({\Tsite})$ (eV) & $0.222$ & $0.557$ & $0.085$\\
\bottomrule
\end{tabular}
\end{table}

\subsection{The strain window and the sensitivity to $c/a$}
\label{sec:window}

Two questions remain: is the T-site picture valid down to $-10\,\%$,
and how much of the strain dependence is caused by the in-plane
compression rather than by the imposed axial ratio?

For the first question we extended the 4-atom-cell calculations to $-8$
and $-10\,\%$ (Table~S3). At $-8\,\%$ all three starting
sites (T, constrained $\Oz$, displaced $\Oz$) relax to the same energy,
$-0.5003$~eV/H, and the barrier is zero; the $\Gamma$ spectrum of the
resulting structure has no imaginary mode, the lowest frequency being
$+9.9$~cm$^{-1}$. At $-10\,\%$ the same behaviour persists
($-0.4613$~eV/H, zero barrier, lowest mode $+2.3$~cm$^{-1}$). Both
lowest frequencies are small and the second is at the edge of the
numerical noise of the dynamical matrix; since we computed no dispersion,
we state only that no instability was found at $\Gamma$, not that the
structure is dynamically stable. The T well
has merged with the $\Oz$ well: the two sites are no longer
distinguishable and the potential is a single, very flat minimum. The
drift of the relaxed coordinate (Fig.~\ref{fig:sites}d) is the signature
of this merging: at $-6\,\%$ the 4-atom cell already places H at
$y=0.450$, i.e.\ $80\,\%$ of the way from T to $\Oz$.

\begin{figure}[t]
\centering
\includegraphics[width=0.95\textwidth]{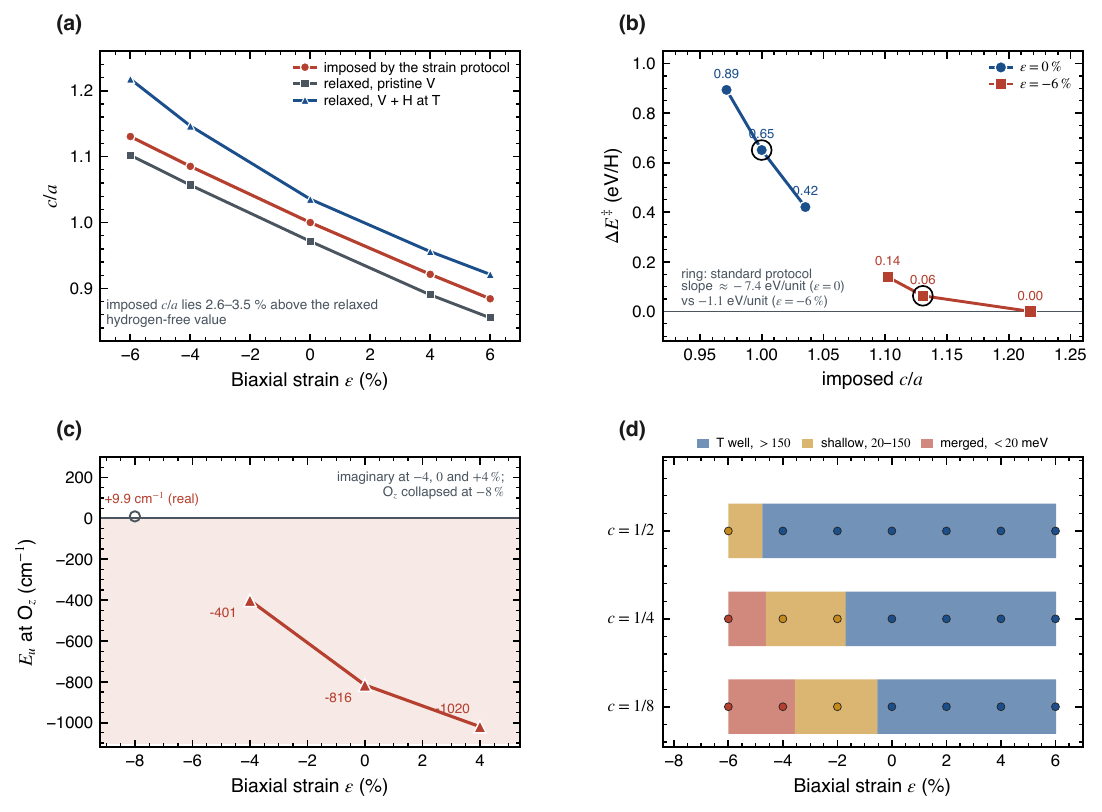}
\caption{Strain window and $c/a$ sensitivity. (a) Axial ratio imposed by
Eq.~\eqref{eq:strain} compared with the relaxed values of pristine V and
of V+H. (b) Barrier versus imposed $c/a$ at fixed in-plane strain
($\varepsilon=0$ and $-6\,\%$), including the standard-protocol points. (c) $E_u$ soft mode of $\Oz$
versus strain; the open symbol at $-8\,\%$ is the collapsed structure,
which has no such mode. Three classes of the constrained-saddle energy $\Delta E^{\ddagger}=\dH(\Oz^{\rm sym})-\dH(\Tsite)$: T well ($>150$~meV,
blue), shallow well ($20$--$150$~meV, gold) and merged wells
($<20$~meV, red, $\Oz$ no longer a separate saddle). Filled circles are
the seven calculated strains of each series; the bands are linear
interpolation between them, not computed phase boundaries, and the
transitions therefore locate where the interpolation crosses a threshold.
The two borderline points are $c=1/2$ at $-6\,\%$ ($0.063$~eV,
shallow) and $c=1/8$ at $-4\,\%$ ($0.007$~eV, merged).}
\label{fig:window}
\end{figure}

For the second question we repeated the calculations with the axial
ratio fixed at the relaxed values of pristine V ($c/a=0.9715$ at
$0\,\%$, $1.1021$ at $-6\,\%$) and of the H-loaded cell ($1.0354$ and
$1.2176$), keeping the in-plane parameter at $a=a_0(1+\varepsilon)$.
At $\varepsilon=0$ the barrier changes from $0.651$ in the standard
protocol ($c/a=1.000$) to $0.894$ at $c/a=0.9715$ and $0.421$ at
$1.0354$; at $\varepsilon=-6\,\%$ it changes from $0.063$
($c/a=1.1305$) to $0.139$ at $1.1021$ and $0.000$ at $1.2176$
(Fig.~\ref{fig:window}b, Table~S3). At fixed in-plane strain
the barrier decreases monotonically with increasing $c/a$, but the slope
is not universal: a linear fit gives about $-7.4$~eV per unit $c/a$ at
$\varepsilon=0$ versus $-1.1$~eV per unit at $\varepsilon=-6\,\%$. The
axial ratio and the in-plane strain therefore act together, and the
protocol-induced $c/a$ constraint contributes substantially to the
strain dependence --- but a single $c/a$ scaling law does not hold
across strains.

Figure~\ref{fig:window}a summarises the geometry: at every strain
the imposed ratio lies between the relaxed values of pristine V and of
the H-loaded cell, so that constrained calculations fall between the two
limiting behaviours.
Figure~\ref{fig:window}c follows the $E_u$ soft mode of
$\Oz$ across the window: $-1020$~cm$^{-1}$ at $+4\,\%$, $-816$~cm$^{-1}$
at $0\,\%$ and $-401$~cm$^{-1}$ at $-4\,\%$; its magnitude grows with
tension and shrinks with compression. The mode can only be evaluated
while the $\Oz$ stationary point exists as a separate geometry, which is
the case down to $-4\,\%$: between $-4$ and $-6\,\%$ the $\Oz$ energy
becomes degenerate with that of T, and the mode is no longer defined.
The barrier and the soft mode therefore disappear over the same
\emph{interval} rather than at a single strain, and the coincidence is
one of trend, not of a precisely located crossing. At $-8\,\%$ the
$\Oz$ geometry is no longer a separate well: it collapses into T, whose
spectrum has no imaginary mode at $\Gamma$ ($+9.9$~cm$^{-1}$). Figure~\ref{fig:window}d condenses the result into a schematic
map of $\Delta E^{\ddagger}$: three classes, separated at $150$ and
$20$~meV, with a T well above $150$~meV, a shallow well between $20$ and
$150$~meV, and a merged well below $20$~meV in which $\Oz$ survives only as
the meeting point of the two wells. The classes are defined on
$\Delta E^{\ddagger}=\dH(\Oz^{\rm sym})-\dH(\Tsite)$, not on the barrier
alone, and the two borderline cases are explicit: $c=1/2$ at $-6\,\%$
has $\Delta E^{\ddagger}=0.063$~eV and is shallow, $c=1/8$ at $-4\,\%$
has $0.007$~eV and is merged. Each row is interpolated linearly between
the seven calculated strains, so the coloured transitions mark where the
interpolation crosses a threshold, not a computed phase boundary.

\begin{table}[t]
\centering
\caption{Eight-atom cell ($c=1/8$): formation energies of the T and
constrained $\Oz$ geometries and the barrier, on the same seven strain
points used for the smaller cells. At the three strains where the
$\Oz$-started relaxation was also followed ($-6$, $0$ and
$+6\,\%$), it ends in the T minimum, with an energy difference of
$-0.001$, $-0.001$ and $+0.007$~meV, i.e.\ below the $0.1$~meV
tabulation resolution; this path difference is not tabulated because
the two paths coincide. All values carry the $\sim10$~meV numerical
uncertainty of Sec.~\ref{sec:methods}.}
\label{tab:c18}
\small
\setlength{\tabcolsep}{4.2pt}
\begin{tabular}{lccccccc}
\toprule
$\varepsilon$ & $-6\,\%$ & $-4\,\%$ & $-2\,\%$ & $0\,\%$ & $+2\,\%$ & $+4\,\%$ & $+6\,\%$\\
\midrule
$\dH({\Tsite})$ (eV/H) & $-0.5746$ & $-0.5590$ & $-0.5589$ & $-0.5752$ & $-0.6005$ & $-0.6194$ & $-0.6319$\\
$\dH(\Oz^{\rm sym})$ (eV/H) & $-0.5746$ & $-0.5525$ & $-0.4901$ & $-0.3954$ & $-0.2878$ & $-0.1605$ & $-0.0107$\\
$\Delta E^{\ddagger}$ (eV/H) & $0.000$ & $0.007$ & $0.069$ & $0.180$ & $0.313$ & $0.459$ & $0.621$\\
\bottomrule
\end{tabular}
\end{table}

\section{Discussion}
\label{sec:disc}

Three statements summarise this audit.

First, T is the lowest minimum among the three high-symmetry
geometries at every strain we computed in a relaxed cell ($-6$ to
$+6\,\%$ for all three concentrations, down to $-10\,\%$ for $c=1/4$), and
the apparent $\Oz$ preference under compression is a relaxation artefact:
relaxing the T geometry lowers its energy by $0.25$~eV/H at $-6\,\%$
($c=1/2$) and $0.45$~eV/H ($c=1/4$), larger than the $0.19$ and
$0.20$~eV/H by which the unrelaxed $\Oz$ site appears lower at the same
strain. At $-4\,\%$ the static separation between T and the
constrained $\Oz$ saddle ($29$~meV) is already smaller than the
$0.08$~eV vibrational renormalisation of Sec.~\ref{sec:phon}, so the T
preference there is a statement about static energies only, and the
two geometries should be regarded as merging rather than as ordered.
This has a direct experimental consequence: a
measured shift of the absorption energy under compression should not be
read as a change of site occupancy unless the out-of-plane lattice
response is known. In Fe/V superlattices the out-of-plane expansion is
constrained by the multilayer stack, and that constrained case may
approach our unrelaxed limit; the measured shifts
\citep{andersson1997,burkert2001,xin2014} cannot therefore be excluded as
containing a frozen-lattice component, although the strain distribution of
a real superlattice is not the uniform biaxial state used here, so the
comparison remains qualitative.

Second, $\Oz$ is not a well but a second-order saddle, and the barrier is
a property of its soft mode. The magnitude of the $E_u$ frequency grows
with tension ($816$~cm$^{-1}$ at $0\,\%$, $1020$~cm$^{-1}$ at
$+4\,\%$) and shrinks under compression ($401$~cm$^{-1}$ at
$-4\,\%$); between $-4$ and $-6\,\%$ the $\Oz$ geometry becomes
degenerate with T and the mode is no longer defined. Because two
directions are unstable, the barriers reported here are
constrained-saddle energies: the maximum along the symmetric path, and
therefore an upper bound to the minimum-energy-path barrier, which we
have not computed. They are nevertheless the quantity that any
symmetry-restricted total-energy comparison returns, and it is this
quantity that differs between cells ($0.651$, $0.273$ and $0.180$~eV at
zero strain). The same soft mode would set the scale of low-temperature hydrogen
mobility in strained films \emph{if} the symmetric path were the
minimum-energy path, which we have not verified; we therefore read these
numbers as static barriers of the symmetric slice, not as migration
barriers: at
$+6\,\%$ the static barrier is $1.60$~eV, eight times larger than at
$-4\,\%$ ($0.202$~eV), and the ZPE correction of Sec.~\ref{sec:phon}
shifts both by $0.03$--$0.10$~eV without changing that ratio.

Third, the lowest concentration of the $1\times1\times L$ series ($c=1/8$)
differs from $c=1/4$ by $27$~meV/H at zero strain and by $83$~meV/H at
$-6\,\%$, and the 17-atom $2\times2\times2$ cell lies a further
$143$~meV/H below it at $0\,\%$: the
cell-size effect is the largest systematic term in the dataset and it
is not converged, so $c=1/8$ is a finite-size comparison rather than a
dilute limit, and the $0.180$~eV barrier is the constrained-saddle value
of that cell. The H--H interaction itself is strongly screened and
strain-dependent:
$u$ decays from $0.18$ to $0.03$~eV/H between $-6$ and $+6\,\%$, and
the fixed-cell estimates ($0.026$--$0.048$~eV/H) are of the same size as
the relaxed value ($0.057$~eV/H at $0\,\%$), although the two protocols
compare different concentration pairs and do not yield a quantitative
elastic/electronic decomposition. For superlattice modelling
this suggests that the concentration dependence of the absorption energy
is largely lattice-mediated, linked to the elastic constants that control
the out-of-plane expansion~\citep{greiner1979}, rather than a purely
chemical H--H term.

Finally, the $c/a$ sensitivity shows that the axial ratio and the
in-plane strain act together rather than through a single scaling law:
at fixed $\varepsilon=0$ the barrier falls by about $0.47$~eV as $c/a$
increases from $0.972$ to $1.035$ (Table~S2), whereas at $\varepsilon=-6\,\%$ the
dependence is several times weaker. A film whose axial ratio is pinned
by a substrate will nonetheless have site energetics set jointly by the
substrate-imposed $c/a$ and the in-plane mismatch. This may explain
why V/MgO and Fe/V multilayers with similar in-plane strain show
different hydrogen absorption energies~\citep{zhang2026,xin2014},
and why strain-engineered trapping in bcc Fe responds to related
elastic control~\citep{xia2026}.

\section{Conclusions}
\label{sec:concl}

We have re-examined the site occupancy of hydrogen in biaxially
strained bcc vanadium with a workflow covering four convergence checks up to a 17-atom
cell, three $1\times1\times L$ concentrations, DFPT phonons with a $q$-mesh
correction, and an NEB band along the symmetric T--$\Oz$--T path.
The main conclusions are:

\begin{enumerate}
\item With the internal coordinates relaxed at the imposed in-plane
lattice and axial ratio, the tetrahedral site is the lowest {\em static}
minimum among the three high-symmetry geometries at every strain from
$-6$ to $+6\,\%$ (and down to $-10\,\%$ for $c=1/4$). Unrelaxed
geometries place $\Oz$ below T beyond $-4.6\,\%$, but relaxation lowers
the T energy by $0.05$--$0.45$~eV/H and both starting geometries end in
the same T-centred minimum; where the wells merge (below $-4\,\%$ for
$c=1/4$, below $-6\,\%$ for $c=1/8$) that minimum is a single flat well
shared with $\Oz$. The two relaxation paths end in the same geometry to
within the $0.1$~meV output precision --- a statement about the printed
digits, not about accuracy, which is $\sim10$~meV (Sec.~\ref{sec:methods}).
Below $-4\,\%$ the static T--$\Oz$ separation is smaller than the
vibrational renormalisation, so the preference there is a static
statement only.
\item $\Oz$ is a second-order saddle, born from a two-fold degenerate
$E_u$ imaginary mode, and not a transition state. The barrier reported
here is the maximum along the symmetry-constrained path and is therefore
an upper bound to the minimum-energy-path barrier. Its constrained-saddle
value is $0.651$, $0.273$ and $0.180$~eV at
zero strain for $c=1/2$, $1/4$ and $1/8$, growing with tension at
$+0.129$ and $+0.070$~eV per $1\,\%$ for $c=1/2$ and $c=1/4$. An NEB
band whose central image is that saddle reproduces the $c=1/2$ value
along a $1.74$~\ang{} path, which checks the path geometry and the
symmetry of the two wells rather than the barrier height. Zero-point
energy renormalises these values by $0.03$--$0.10$~eV, with a sign that
depends on the treatment of the two unstable modes.
\item Under compression the T well drifts towards $\Oz$
($y:0.25\to0.45$ at $-6\,\%$, $c=1/4$) and merges with it at
$-6\,\%$ and below for $c=1/4$ and $c=1/8$ (the 2-atom cell retains a
$0.063$ barrier at $-6\,\%$); at $-8$ and $-10\,\%$ every starting geometry gives
the same energy, a zero barrier and no imaginary $\Gamma$ mode, although
no dispersion was computed.
\item The repulsive H--H interaction is strongly
strain-dependent ($0.18\to0.03$~eV/H from $-6$ to $+6\,\%$), with a
substantial direct repulsion that survives without lattice relaxation.
The 8-atom cell ($c=1/8$) differs from the 4-atom cell by $27$~meV/H at
zero strain and by $83$~meV/H at $-6\,\%$, so cell-size convergence is
not reached and $c=1/8$ is not a dilute limit. The 17-atom cell lowers
the minimum by a further $143$ and $112$~meV/H at $0$ and $-4\,\%$, but it
exists at three strains only and has no $\Oz$ saddle; it therefore bounds
the cell-size error of the site \emph{energies} without testing the
site \emph{ordering} or any barrier of the dilute limit.
\item Zero-point energy shifts the absolute formation energies of the
cells and strains where the H-local modes were computed ($c=1/2$ and
$1/4$ at $0$, $\pm4\,\%$) by $0.132$--$0.162$~eV/H --- the H local modes
plus a $+4$ to $+9$~meV V-sublattice term, computed in the 3-atom cell and
estimated at $+4$~meV for the 4-atom one; other cells and strains carry no
vibrational correction --- and renormalises the barriers by
$0.03$--$0.10$~eV without reversing their strain trend, the sign of the
correction depending on the treatment of the two unstable modes; the
isotope shift is
$\Delta H({\rm H})-\Delta H({\rm D})=0.045$~eV/H, obtained as the
solid-state difference ($0.083$~eV) less half of the molecular one
($0.039$~eV). The electronic structure (H $1s$ at $-5.7$ to
$-6.4$~eV, projected DOS at $E_F$ $\le 0.017$~states/eV\,cell) limits the
$1s$ weight at $E_F$ but does not by itself determine transport, and the
Löwdin charges correlate with, rather than explain, the site ordering.
\item At fixed in-plane strain the barrier decreases with increasing
axial ratio (about $-7.4$~eV per unit $c/a$ at $\varepsilon=0$,
flattening to about $-1.1$~eV per unit at $\varepsilon=-6\,\%$), so the
imposed $c/a$ protocol and the in-plane strain jointly control the site
energetics; the resulting schematic
map delimits where the T-site picture applies.
\end{enumerate}

\section*{Limitations}

Seven limitations should be kept in mind. (i) The strain protocol
over-constrains $c/a$ by $2.6$--$3.5\,\%$; we quantified its effect but did
not perform a variable-cell relaxation at every strain, which would
require a different and much larger set of calculations.
(ii) The 2-atom cell is too small to capture the out-of-plane response
under strong compression, which is why its barrier does not vanish at
$-6\,\%$; all statements about the collapse are therefore made for
$c=1/4$ and $c=1/8$. The NEB run was performed only in the 2-atom
cell, so the barrier of the larger cells rests on constrained-saddle
energies.
(iii) The functional is PBEsol, which underestimates the lattice
constant of V by $2.4\,\%$, and only $\Gamma$-point and coarse
$q$-mesh phonons were computed, so the dispersion is not tested; the
$E_u$ frequency may carry a
systematic error of a few per cent, which propagates to the
soft-mode-crossing strain. Finite-temperature effects (anharmonicity,
configurational entropy) are not included.
(iv) No symmetry-broken path search was performed. Because $\Oz$ has two
imaginary modes, the barrier quoted throughout is a constrained-saddle
energy and an upper bound to the minimum-energy-path barrier; a
climbing-image band started from a path displaced along the second
unstable mode is the calculation that would settle by how much the true
barrier lies below it.
(v) The zero-point correction to the barrier is itself ambiguous for the
same reason: omitting the two imaginary modes gives
$0.08$--$0.10$~eV, counting them as $|\omega|$ gives
$+0.01$ to $+0.04$~eV, and a negative barrier appears at $-4\,\%$
under the first convention. The vibrational correction is therefore
quoted as a $\pm0.1$~eV uncertainty on the static barriers rather than
as a correction.
(vi) Cell-size convergence is not reached: the largest cell we computed,
17 atoms at $c=1/16$, lies $143$ and $112$~meV/H below the $c=1/8$ value
at $0$ and $-4\,\%$ and $10$~meV/H \emph{above} it at $+6\,\%$, a
difference within the numerical resolution, while going from
$c=1/4$ to $c=1/8$ changed $\dH({\Tsite})$ by only $27$--$83$~meV/H. The
eight-atom series is therefore an upper bound, and the dilute behaviour
of an isolated H remains open.   (vii) The H-local modes, and hence the
zero-point correction, are computed only for $c=1/2$ and $c=1/4$ at $0$ and
$\pm4\,\%$; the $c=1/8$ cell and the $\pm2$, $\pm6\,\%$ points carry no
vibrational correction at all. Of the two terms of that correction, the
V-sublattice term is computed only in the 3-atom cell, and the 4-atom
entry uses its lower end ($4$~meV) as an estimate, so the 4-atom total is
partly estimated rather than fully computed. The $2\times2\times2$
$q$ mesh is $\Gamma$-centred; its points were combined without star
weights, so the $1$~meV mesh effect is an estimate rather than a converged
integral.

\section*{CRediT authorship contribution statement}

\textbf{[Author initials]}: Conceptualization, Methodology, Software,
Validation, Formal analysis, Investigation, Data curation, Writing --
original draft, Writing -- review and editing, Visualization.
The author has read and approved the final manuscript.

\section*{Funding}

This research received no external funding.

\section*{Declaration of competing interest}

The author declares that he has no known competing financial interests
or personal relationships that could have appeared to influence the work
reported in this paper.

\section*{Declaration of generative AI and AI-assisted technologies in the writing process}

During the preparation of this work the author used GitHub Copilot
(Copilot SDK in VS Code) for language editing, numerical consistency
checking, and code and arithmetic review. The author reviewed and edited
all content and takes full responsibility for the content of the
publication.

\section*{Data availability}

The \textsc{Quantum ESPRESSO} input files for every configuration
reported here, the final relaxed geometries in \texttt{.cif} format, the
site-energy and constrained-saddle tables, the NEB band, the
$\Gamma$-point phonon data, and the scripts that regenerate every figure
are provided as a single archive accompanying this manuscript. The
archive will additionally be deposited in a public repository with a DOI
at the time of publication, so that no result reported here requires a
request to the author.

\section*{Acknowledgements}

The author thanks the Quantum ESPRESSO developers for making the
code available and the computing facilities on which the calculations
were run.


\bibliographystyle{plainnat}
\bibliography{references}

\end{document}